%% file: main.tex
\pdfoutput=1
\documentclass[letterpaper,twocolumn,10pt]{article}
\usepackage{usenix2019_v3}

\input{preamble}

\input{macros}

\begin{document}

\title{\Large\bf \sysname: Discovering Cloud Telemetry Semantics for Agentic Querying}

\author{%
\parbox[t]{.27\textwidth}{\centering{\rm Lucas Castanheira}\thanks{Work done while at Microsoft Research.}\\Carnegie Mellon University}%
\parbox[t]{.27\textwidth}{\centering{\rm Philip A. Bernstein}\\Microsoft Research}%
\parbox[t]{.27\textwidth}{\centering{\rm Jonathan Mace}\\Microsoft Research}%
}
\date{}

\maketitle

\hypersetup{
  pdftitle={Kustodian: Discovering Cloud Telemetry Semantics for Agentic Querying},
  pdfauthor={Lucas Castanheira, Philip A. Bernstein, Jonathan Mace},
}

\begin{abstract}
\input{sections/00-abstract}

\end{abstract}

\input{sections/01-introduction}
\input{sections/02-motivation}

\input{sections/03-approach}

\input{sections/04-design}

\input{sections/05-implementation}

\input{sections/06-evaluation}

\input{sections/07-related-work}

\input{sections/08-discussion}

\input{sections/09-conclusion}

\bibliographystyle{plain}
\bibliography{references,validatedrefs}

\clearpage
\appendix
\input{sections/10-appendix}

\end{document}

%% file: preamble.tex
\makeatletter
\renewcommand{\@maketitle}{\newpage
  \vbox to \dimexpr2.5in-27.5mm\relax{
    \vspace*{\fill}
    \begin{center}
      {\Large\bf \@title \par}
      \vskip 20.2pt
      {\large\it
        \lineskip .25em
        \begin{tabular}[t]{c}\@author
        \end{tabular}\par}
    \end{center}
    \par
    \vskip 8.2mm
  }
}
\makeatother

\usepackage{graphicx}
\usepackage{xspace}
\usepackage{amsmath}
\usepackage{booktabs}
\usepackage{tabularx}
\usepackage{enumitem}
\usepackage{listings}
\usepackage{comment}
\usepackage{multirow}
\usepackage{bigdelim}
\usepackage{pifont}
\usepackage{inconsolata}

\definecolor{figurecolor}{RGB}{22,90,220}
\definecolor{citecolor}{RGB}{198,81,19}

\hypersetup{
  colorlinks=true,
  urlcolor=black,
  linkcolor=figurecolor,
  citecolor=citecolor,
  pdfstartview=FitH,
}

\usepackage[capitalize,noabbrev,nameinlink]{cleveref}

\usepackage[hang,flushmargin,bottom]{footmisc}

\usepackage{etoolbox}
\makeatletter
\let\tm@footmiscfntext\@makefntext
\let\tm@footmiscfnmark\@makefnmark
\patchcmd{\maketitle}{\@thanks}
  {\let\@makefntext\tm@footmiscfntext\let\@makefnmark\tm@footmiscfnmark\@thanks}
  {}{\PackageWarning{preamble}{Could not align \string\thanks\space footnotes}}
\makeatother

\usepackage{subcaption}

\usepackage{titlesec}
\titleformat{\section}{\large\bfseries}{\thesection}{0.6em}{}
\titleformat{\subsection}{\fontsize{11}{13}\selectfont\bfseries}{\thesubsection}{0.6em}{}
\titleformat{\subsubsection}{\normalsize\bfseries}{\thesubsubsection}{0.6em}{}
\titlespacing*{\section}{0pt}{1.8mm}{.9mm}
\titlespacing*{\subsection}{0pt}{1.7mm}{.8mm}
\titlespacing*{\subsubsection}{0pt}{2mm}{0.5mm}
\titleformat{\paragraph}[hang]{\normalsize\bfseries}{\theparagraph}{0.6em}{}
\titlespacing*{\paragraph}{0pt}{1.7mm}{0.5mm}

\usepackage{setspace}
\providecommand{\Description}[1]{}

\crefname{section}{\S}{\S\S}
\Crefname{section}{\S}{\S\S}

\crefformat{section}{#2\S#1#3}
\Crefformat{section}{#2\S#1#3}

\crefrangeformat{section}{#3\S\S#1#4--#5#2#6}
\Crefrangeformat{section}{#3\S\S#1#4--#5#2#6}

\crefmultiformat{section}{#2\S\S#1#3}{ and~#2#1#3}{, #2#1#3}{, and~#2#1#3}
\Crefmultiformat{section}{#2\S\S#1#3}{ and~#2#1#3}{, #2#1#3}{, and~#2#1#3}

\crefrangemultiformat{section}{#3\S\S#1#4--#5#2#6}{ and~#3#1#4--#5#2#6}{, #3#1#4--#5#2#6}{, and~#3#1#4--#5#2#6}
\Crefrangemultiformat{section}{#3\S\S#1#4--#5#2#6}{ and~#3#1#4--#5#2#6}{, #3#1#4--#5#2#6}{, and~#3#1#4--#5#2#6}
\crefalias{paragraph}{section}
\def\Snospace~{\S{}}

\crefname{figure}{Fig.}{Figs.}
\Crefname{figure}{Fig.}{Figs.}
\crefname{subfigure}{Fig.}{Figs.}
\Crefname{subfigure}{Fig.}{Figs.}

\usepackage{stfloats}

\usepackage{framed}

\graphicspath{{figures/}}

\definecolor{kqlkeyword}{RGB}{0,0,180}
\definecolor{kqlfunction}{RGB}{120,0,140}
\definecolor{kqlstring}{RGB}{160,60,0}
\definecolor{kqlcomment}{RGB}{110,110,110}
\lstdefinelanguage{KQL}{
  morekeywords={let,where,project,project-away,project-rename,extend,summarize,
    order,sort,by,asc,desc,join,on,kind,union,take,limit,top,distinct,count,
    mv-expand,parse,render,and,or,not,has,in,contains,startswith,between},
  morekeywords=[2]{ago,now,toscalar,arg_max,arg_min,max,min,avg,sum,dcount,
    make_list,bin,todatetime,tostring,toint,tolong,isnull,isnotnull,
    isempty,iff,coalesce,strcat,replace_string,split,extract},
  sensitive=true,
  morecomment=[l]{//},
  morestring=[b]',
  morestring=[b]",
}
\lstdefinestyle{kql}{
  language=KQL,
  keywordstyle=\color{kqlkeyword}\bfseries,
  keywordstyle=[2]\color{kqlfunction},
  stringstyle=\color{kqlstring},
  commentstyle=\color{kqlcomment}\itshape,
  escapeinside={(*@}{@*)},
}

\lstdefinestyle{kqlmot}{upquote=true,
  style=kql,
  basicstyle=\ttfamily\fontsize{6.4}{6.9}\selectfont,
  aboveskip=0pt,
  belowskip=0pt,
  xleftmargin=0.4em,
  framexleftmargin=0.4em,
  framexrightmargin=0.4em,
  framextopmargin=0pt,
  framexbottommargin=0pt,
  linewidth=\columnwidth,
}

\microtypesetup{tracking=true}
\SetTracking{encoding = *, shape = sc}{0}
\SetTracking[no ligatures = {f}, outer spacing = {235,150,60}]%
            {encoding = *, family = tt*}{-30}
\makeatletter
\NewCommandCopy{\sysname@origttfamily}{\ttfamily}
\RenewDocumentCommand{\ttfamily}{}{\sysname@origttfamily\lsstyle}
\makeatother

%% file: macros.tex
\newcommand{\sysname}{Kustodian\xspace}

\newcommand{\msft}{Microsoft\xspace}
\newcommand{\kusto}{Kusto\xspace}
\newcommand{\kustoid}{kusto}
\newcommand{\kql}{KQL\xspace}
\newcommand{\azureappservice}{Azure App Service\xspace}
\newcommand{\appservice}{App Service\xspace}
\newcommand{\azurestorage}{Azure Storage\xspace}
\newcommand{\azurenetworking}{Azure Networking\xspace}

\newcommand{\numhandlers}{37\xspace}

\newcommand{\eg}{\textit{e.g.}\xspace}
\newcommand{\ie}{\textit{i.e.}\xspace}
\newcommand{\cf}{cf.\xspace}
\newcommand{\apriori}{\textit{a priori}\xspace}
\newcommand{\fakepara}[1]{\par\addvspace{.75mm}\noindent\textbf{#1}\hspace{1.5mm}}

\newcommand{\challenge}[2]{\subsubsection*{Challenge #1: #2}}
\newcommand{\hollowmarker}{\protect\raisebox{.15ex}{\setlength{\unitlength}{1pt}\begin{picture}(6,6)\linethickness{.6pt}\put(3,3){\circle{5.2}}\end{picture}}\xspace}
\newcommand{\filledmarker}{\protect\raisebox{.15ex}{\setlength{\unitlength}{1pt}\begin{picture}(6,6)\put(3,3){\circle*{5.6}}\end{picture}}\xspace}
\definecolor{consist4}{HTML}{226B64}
\definecolor{consist3}{HTML}{8CC0AE}
\definecolor{consist2}{HTML}{DEDBCE}
\definecolor{consist1}{HTML}{E4A77D}
\definecolor{consist0}{HTML}{A74936}
\DeclareRobustCommand{\swatch}[1]{{\color{#1}\rule[-.15ex]{1.5ex}{1.5ex}}}
\newenvironment{examplequote}
  {\par\nopagebreak\addvspace{1.5mm}\nopagebreak\noindent\hspace*{2mm}{\color{black!35}\vrule width 0.8pt}\hspace{2mm}%
   \begin{minipage}[c]{\dimexpr\linewidth-6mm-0.8pt\relax}\itshape}
  {\end{minipage}\par\addvspace{1.5mm}}

\newenvironment{instructionquote}
  {\par\addvspace{1.5mm}%
   \MakeFramed{\advance\hsize-\width\FrameRestore}\small\itshape\setlength{\parindent}{0pt}\setlength{\parskip}{3pt}}
  {\endMakeFramed\par\addvspace{1.5mm}}

\newcommand{\wstep}[1]{\noindent\hspace{1mm}\ding{\the\numexpr171+#1\relax}}

\newsavebox{\cgbox}
\newlength{\cglabw}\newlength{\cgbrw}\newlength{\cginner}\newlength{\cgtmp}
\newlength{\cgclsw}\newlength{\cglast}
\newcommand{\cgcols}{}
\newcommand{\classgroupcols}[1]{\renewcommand{\cgcols}{#1}}
\newcommand{\classgroupinit}[1]{%
  \delimiterfactor=1000 \delimitershortfall=0pt
  \settoheight{\cglabw}{\scriptsize\bfseries Ag}%
  \settodepth{\cgtmp}{\scriptsize\bfseries Ag}%
  \addtolength{\cglabw}{\cgtmp}%
  \settowidth{\cgbrw}{$\left[\rule{0pt}{120pt}\right.$}%
  \setlength{\cginner}{\dimexpr#1-\cglabw-\cgbrw-1pt\relax}%
}
\newcommand{\cgbuild}[1]{%
  \global\setbox\cgbox=\hbox{%
    \expandafter\tabular\expandafter{\cgcols}#1\endtabular}%
}
\newcommand{\cgbrace}{%
  \makebox[\cgbrw][l]{$\left[\vcenter{\hbox{\vrule width0pt
    height\ht\cgbox depth\dp\cgbox}}\right.$}%
}
\newcommand{\classgroup}[2]{%
  \cgbuild{#2}%
  $\vcenter{\hbox{\rotatebox[origin=c]{90}{\textbf{#1}}}}$ &
  \cgbrace\kern1pt$\vcenter{\hbox{\usebox{\cgbox}}}$ \\%
}
\newcommand{\classgrouphead}[1]{%
  \cgbuild{#1}%
  & \kern\cgbrw\kern1pt$\vcenter{\hbox{\usebox{\cgbox}}}$ \\%
}

\definecolor{classrefcolor}{RGB}{178,24,43}
\newcommand{\clsref}[1]{\textcolor{classrefcolor}{#1}}

\definecolor{calloutcolor}{RGB}{198,81,19}
\newcommand{\circone}{\protect\raisebox{-0.5pt}{\textcolor{calloutcolor}{\ding{192}}}\xspace}
\newcommand{\circtwo}{\protect\raisebox{-0.5pt}{\textcolor{calloutcolor}{\ding{193}}}\xspace}
\newcommand{\circthree}{\protect\raisebox{-0.5pt}{\textcolor{calloutcolor}{\ding{194}}}\xspace}
\newcommand{\circfour}{\protect\raisebox{-0.5pt}{\textcolor{calloutcolor}{\ding{195}}}\xspace}
\newcommand{\circfive}{\protect\raisebox{-0.5pt}{\textcolor{calloutcolor}{\ding{196}}}\xspace}
\newcommand{\circsix}{\protect\raisebox{-0.5pt}{\textcolor{calloutcolor}{\ding{197}}}\xspace}
\newcommand{\circseven}{\protect\raisebox{-0.5pt}{\textcolor{calloutcolor}{\ding{198}}}\xspace}
\newcommand{\circeight}{\protect\raisebox{-0.5pt}{\textcolor{calloutcolor}{\ding{199}}}\xspace}
\newcommand{\circnine}{\protect\raisebox{-0.5pt}{\textcolor{calloutcolor}{\ding{200}}}\xspace}

\newcommand{\lstnote}[1]{%
  \raisebox{0pt}[0pt][0pt]{%
    \raisebox{\dimexpr0.5\fontdimen5\font-0.5\height+0.5\depth\relax}{%
      \textcolor{calloutcolor}{\normalfont\normalsize
        \makebox[1.1em][r]{\ding{\the\numexpr191+#1\relax}}}}}}

\definecolor{figurecolor}{RGB}{22,90,220}
\definecolor{citecolor}{RGB}{198,81,19}

%% file: sections/00-abstract.tex
Production telemetry is easy to collect but hard to interpret.
Tables expose column names and types, but not what the data means, creating a semantic gap between telemetry data and the entity model of the service it observes.
LLM-driven agents
resort to \emph{query-time exploration}: they sample values, calculate statistics, and pattern-match the data, and often settle on the first plausible interpretation.
When agents misinterpret telemetry semantics they suffer \emph{silent failures}: queries appear correct and execute without errors but the results are misleading or wrong.
To improve agent correctness, we circumvent query-time exploration.
Our solution, \sysname, instead directly informs agents with \emph{semantic schemas}: reusable descriptions of the service entity model, the physical telemetry, and how to map between the two.
\sysname discovers those semantics \apriori with an agent-based discovery pipeline and records them in a knowledge graph.
Several challenges arise when using agents in this setting: agents often improvise inefficient and error-prone investigation strategies, and terminate prematurely without full coverage.
To address these challenges, \sysname supplies agents with source code, query logs, documentation, and precomputed analyses of the data; guides them with investigation strategies for known classes of semantics; and tracks their progress to prevent early termination.
In our production evaluation across three cloud services, agents using \sysname answer questions with 82.8\% accuracy, compared to 27.5\% without it.  Simultaneously, \sysname reduces agents' total database CPU load by 11.3\texttimes.

%% file: sections/01-introduction.tex
\section{Introduction}
\label{sec:introduction}

Production telemetry is the empirical foundation of cloud operations.
At \msft{}, semi-structured telemetry and logs are stored in \textit{\kusto}\footnote{Azure Data Explorer is the public-facing service backed by \kusto.}, a relational time-series database that spans many hundreds of services, tens of thousands of tables, and exabytes of data, while serving many millions of queries per day~\cite{azuredataexplorer}.
Comparable telemetry stores support operations at other hyperscalers --- Google's Monarch~\cite{monarch-vldb20} and Meta's Scuba~\cite{scuba-vldb13} --- and in the dominant open-source observability stack around Prometheus \cite{prometheus-naming}.

The resulting telemetry supports a spectrum of consumers, from fixed to free-form.
Dashboards, alerts, and automation run fixed queries continuously; runbooks script the querying sequence
for troubleshooting known incident types; and engineers conduct open-ended investigations by issuing \kusto queries (\kql).
\emph{Agents} span the same spectrum, and today account for 78\% of authored query traffic in the services we study (\cref{fig:intro-agent-share}).
Agents execute the runbooks a human once ran step by step; incident management platforms trigger agents that diagnose incoming incidents~\cite{rcacopilot,llm-agents-rca}; and engineers pose ad-hoc questions to assistants (\eg Copilot~\cite{copilot-cli}) that translate intent, execute queries, and return answers.
\looseness=-1

\input{figures/fig-intro-agent-share}

Yet agents underperform on free-form telemetry querying.
When agents lack \apriori knowledge of the telemetry database, they must resort to \emph{query-time exploration}: agents read table schemas, sample values, calculate statistics, and best-effort pattern-match the data, to infer the telemetry semantics relevant to the task.
Query-time exploration is brittle and error-prone because agents often settle on the first plausible interpretation that passes cursory validation.
Nothing signals to the agent that its interpretation is complete or correct, and queries execute without errors.
This can lead to silent failures, where queries appear reasonable but are based on incorrect assumptions, so produce results that are misleading or wrong.
Consequently, on complex real-world datasets, agents often answer operational questions incorrectly, even with access to existing runbooks (\cf~\cref{sec:motivating-example-storage,sec:evaluation}).

We identify several underlying challenges.  First, semantics cannot be reliably inferred from data alone; data demonstrates only what \emph{has} occurred, not what \emph{can} occur.  Second, agents improvise poorly, choosing ineffective investigation strategies that can inadvertently reinforce incorrect assumptions.  Third,
the agent's exploration is driven by a user's question, which introduces a tension between thorough investigation and answer latency, while also misleading the agent into narrowing its investigation scope.  Orthogonal to correctness, query-time exploration causes redundant work across sessions that re-discover the same semantics.

We address these challenges with \sysname, a system that enables agents to avoid query-time exploration.  Instead, agents leverage precomputed \emph{semantic schemas} that systematically document telemetry semantics: the service's high-level entity model, nuances of the telemetry's physical representation, and correct mapping between the two.
Like query-time exploration, \sysname uses agents to discover and record semantics, and faces similar challenges.  However, \sysname is an \emph{offline} pipeline that is not constrained by a pending user query, and can instead target comprehensive discovery: \sysname discovers and documents semantics once; those are re-used across all subsequent query-time agents.

Our key insight is that, in an offline setting, comprehensive discovery can be guided and tracked systematically: we can directly supply investigation techniques and precomputed analyses for known categories of semantics; and we can track investigation coverage to prevent agents from overlooking objectives or terminating early.  The agent's primary responsibility is then just interpreting the findings.  \sysname exposes agents to multiple evidence sources -- query logs, source code, documentation, and data -- to identify and corroborate semantics that the database alone cannot reveal.  For large, production-scale telemetry databases, \sysname decomposes the task into tractable units, assigns them to agents which carry out investigations, and incrementally builds a knowledge graph, from which semantic schemas are ultimately rendered.

We have implemented \sysname and integrated it with three production \msft services -- \azurenetworking, \azurestorage, and \azureappservice.
\sysname improves accuracy on operational questions to 82.8\% from 27.5\% for the same agent without schemas, while reducing total database CPU load by 11.3\texttimes.
Overall, the contributions of this paper are:
\looseness=-1

\begin{itemize}[leftmargin=*,labelsep=0.5\labelsep,itemsep=0pt,parsep=0pt,topsep=0pt,partopsep=0pt,before=\vspace{0pt},after=\vspace{0pt}]
\item A characterization of \emph{query-time exploration} when agents query telemetry.
\item A knowledge graph abstraction for recording telemetry semantics, designed for agents as first-class consumers.
\item The design of an offline agent-based pipeline for systematically discovering telemetry semantics.
\item An empirical evaluation of semantic schemas in downstream agent-mediated tasks.
\end{itemize}

%% file: figures/fig-intro-agent-share.tex
\begin{figure}[t]%
\centering%
\includegraphics[width=\columnwidth]{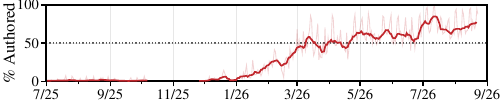}%
\caption{The share of agent-authored telemetry queries has steadily grown, today accounting for 78\% of \azureappservice traffic excluding dashboard and pipeline automation.}%
\label{fig:intro-agent-share}%
\vspace{-2mm}%
\end{figure}

%% file: sections/02-motivation.tex
\section{Motivation}
\label{sec:motivation}

\subsection{Example}
\label{sec:motivating-example-storage}

We begin with an example from \azurestorage, \msft's cloud storage platform.  An engineer is monitoring the status of a physical storage cluster that the service runs on, as the cluster is being decommissioned.
\looseness=-1

\fakepara{Agent Harness.} An \emph{agent} assists the engineer, running in an off-the-shelf harness (\eg Copilot CLI~\cite{copilot-cli}, Claude Code~\cite{claude-code}) configured with \kusto querying tools.
When prompted by the engineer, the harness loops, calling the LLM, invoking the tools it requests, and sending back tool results, until the LLM outputs a text-only response.

\input{listings/lst-mot-stamp-capacity}

\fakepara{Agent Exploration.}  The engineer prompts the agent to report on how many accounts and how much data is currently live on the \texttt{eus-03} storage cluster.  The agent has little \apriori context about the service or its telemetry, so it explores and gathers context using the \kusto tools: the agent lists the database tables and, seeing a table named \texttt{Accounts}, fetches the table's physical schema and samples some rows.  \Cref{tab:capacity-rows} illustrates a stylized sample over 6 of the table's 140 columns.

From the physical schema, the agent fixates on columns \texttt{Account}, \texttt{Cluster}, and \texttt{SizeTB}, which align with the concepts mentioned by the engineer.  The agent thus issues a number of further exploratory queries to understand the data layout:  it confirms that \texttt{eus-03} appears in \texttt{Cluster}; verifies that \texttt{Snapshot} values recur periodically; checks the cardinality and multiplicity of \texttt{Account} within each snapshot; and calculates the numeric range of \texttt{SizeTB}.  All imply this table is suitable for answering the engineer's question.  The agent issues the query in~\cref{fig:capacity-naive}, which filters to the latest \texttt{Snapshot} and the \texttt{eus-03} \texttt{Cluster}, then counts \texttt{Account} and sums \texttt{SizeTB}.  The query results indicate 14 accounts holding 0.1\,TiB of data -- the cluster is effectively empty -- so the agent reports these findings and the conclusion that the cluster's decommission is complete.
\looseness=-1

\fakepara{Telemetry Semantics.}  Throughout our example the agent sought context about the service and its telemetry, before it could answer the engineer's question.  This context spanned parts of the service's \emph{entity model}, \ie the relevant entities, relationships, and rules governing their interactions and behavior over time; and how that maps to the \emph{physical telemetry representation}, \ie how those entities are observed and recorded in tables, columns, rows, and values.  We use the term \emph{telemetry semantics} to refer to all such information, including the service's entity model, physical data representation, and the knowledge needed to correctly map between them.

\fakepara{Agent Mistakes.} Returning to our example, the agent's conclusion was unfortunately incorrect: in reality the cluster still held data for 90 live accounts, totaling 69,080 TiB, and the decommission process was incomplete.  The agent's mistakes and omissions stemmed from one incorrect assumption; we describe them with reference to the numbered circles in~\cref{fig:capacity-queries}.

\noindent \emph{Incomplete Entity Model.}  To correctly calculate accounts and capacity, the agent needed to factor in \emph{regionalized accounts}, a type of account that is partitioned across multiple clusters.  Being unaware of regionalized accounts, the agent erroneously assumed that each account resided on a single cluster.

\noindent \emph{Misinterpreted Table.}  The agent's cardinality queries correctly revealed that within each snapshot there was exactly one row per account; but with one \texttt{Cluster} value, this inadvertently reinforced the incorrect entity model.  The agent did not identify that the column \texttt{Placement} is also relevant, and records the per-cluster shares for regionalized accounts (\cref{fig:capacity-json}).  Fewer than 0.01\% of accounts are regionalized, so \texttt{Placement} was empty for all sampled rows and the agent overlooked it (\circone).

\noindent \emph{Incorrect Mapping.}  The agent's query under-counted accounts and total data on \texttt{eus-03} because it omitted 76 regionalized account partitions.  Although they are rare, regionalized accounts have an outsized impact because only the largest accounts get regionalized.  \Cref{fig:capacity-correct} shows the correct query.  For regular accounts the agent's approach is correct and we can attribute \texttt{SizeTB} to \texttt{Cluster} (\circtwo).  However, for regionalized accounts the query must unpack per-cluster shares from the JSON object stored in \texttt{Placement} (\circthree); this requires also knowing that \texttt{tenant} is synonymous with \texttt{Cluster} but is formatted differently from values in the \texttt{Cluster} column (\circfour).

\subsection{Query-Time Exploration}
\label{sec:motivation:query-time-exploration}

Agents that lack \apriori context about a service and its telemetry must resort to \emph{query-time exploration}, a form of agentic speculation~\cite{agent-first} similar to data exploration by professional data analysts~\cite{kandel-vast12,alspaugh-vast19}.  To understand agent exploration strategies, we analyze 100 random \azureappservice agent sessions from one month.
We summarize our findings here and refer to~\cref{sec:appendix-agent-exploration} for the full analysis.

Agents issue on average 3\texttimes{} more queries than humans per session.
To begin, agents sample rows (87\% of sessions) and use pattern matching and trial and error to search for relevant tables, columns, rows, and values.  Agents search for general vocabulary to find potentially relevant rows, \eg ``error'', ``fail'', and ``exception'' within a message column (61\%); search specific input keywords like ``decommission'' or ``eus-03'' across all columns of a table, to find columns pertaining to an entity (74\%); and run the same query across multiple candidate tables to find which is relevant (49\%).

After finding a target of interest, agents calculate statistics, features, and summaries, to characterize the target or validate expectations about it.  For example, agents sample unique values (26\%), calculate value frequencies, column cardinality and completeness, and numeric distributions.  Investigations often propagate values from one query's results to the next's filters, such as event IDs, instance names, or GUIDs (97\%).  Agents aim for efficient queries by scoping with narrow filters or time ranges, projecting only a few columns, or fine-tuning on small data subsets before scaling up.

\subsection{Challenges}
\label{sec:motivation-challenges}

When agents fail to identify relevant telemetry semantics they produce \emph{silent failures}: semantically incorrect queries that compile, run, and return plausible results with no indication of any error.  This is a failure of the data exploration process, rather than the agent directly misinterpreting observations.  For example, our earlier agent failed because it never knew about regionalized accounts, it never saw non-null \texttt{Placement} values, and it never saw statistics about \texttt{VirtType}.  When we directly provide this evidence, the agent typically does identify the correct semantics and succeed at its task.

This problem is exacerbated in telemetry databases because their metadata and schemas offer little guidance on the underlying data semantics and they exhibit significant semantic heterogeneity~\cite{hull1997managing}.  Telemetry tables are wide, flat, sparsely populated unions of everything their producers emit (\eg 140 columns for our \texttt{Accounts} example); they lack an explicit, well-normalized data model; and semantics are inconsistent both within and across tables, and not obvious from direct inspection.  Telemetry originates at instrumentation in the service's source code; each instrumentation site may be defined by a different developer; and each developer can make ad-hoc, independent choices about what to emit, how to represent it, and when to emit it.  Ingestion pipelines rarely impose a data model, instead persisting it in its raw form.  Consequently, the work of interpreting data and mapping it into an entity model is left to whoever queries the data.

We identify four key challenges that arise in this setting.
\looseness=-1

\challenge{1}{Insufficient Evidence.}
Ground truth semantics arise from outside the database: the service's source code, deployment, configuration, and workloads.  Data records what \emph{has} occurred, not what \emph{can} occur, such as unexercised code paths, enum values not yet emitted, or newly provisioned instances.  Nor does it record \emph{why} data was emitted, \ie the service-level conditions or events that engineers often care about.  Data might be emitted only under unstated conditions, \eg for particular workload subpopulations or at specific intervals, like the periodic \texttt{Accounts} snapshots in our example; agents must infer the meaning of any omissions or missing records.
\looseness=-1

Telemetry does not exhaustively capture a service's state; it is emitted as piecemeal observations, \eg aggregates, snapshots, and lifecycle events.  Answering a query requires knowing how to combine observations coherently, and knowing an entity's lifecycle behavior to infer its state during unobserved periods.  Some meaning is known only to engineers: schemas or values might not match engineers' vocabulary (\eg \texttt{tenant} meaning cluster in our example); tables record raw signals but not the service-level health metrics computed from them; and conventions such as excluding non-production traffic, or magic filters that scope to meaningful rows, are known to engineers but not declared in the data (\cf~\cref{sec:appendix-semantic-questions}).
\looseness=-4

\challenge{2}{Improvised Investigation.}
Agents cannot feasibly inspect trillions of rows of raw data; context window limitations restrict agents to only a few tens of rows or summary aggregates at a time.
Thus agents investigate by querying: they must decide what to look for and how to look for it, without \apriori knowledge of the space of possible semantics.
\looseness=-1

As described in~\cref{sec:motivation:query-time-exploration}, agents often fall back on generic strategies such as keyword search and sampling.  Those strategies work best when the agent already knows what to look for, \eg when searching for keywords, but rely on chance to surface unanticipated semantics, such as regionalized accounts in our example.  Agents are free to choose how they explore, and any given line of inquiry might require multiple successive queries, resulting in a large space of possible investigations.

Even with a well-chosen strategy, agents must implement it correctly as a query over production-scale data.  The agent might need to identify a rare subpopulation, yet sampling a few tens of rows is rarely sufficient to surface it.  Conversely whole-population summaries conceal subpopulation behavior and obscure rare but important cases, which are commonplace in telemetry and often outsized in importance.  A naive query can result in slow database scans and resource exhaustion.  Agents compensate by sampling, narrowing time windows, or imposing strict filtering; however, this can adversely influence the investigation, as rare conditions can be missed if they fall outside of the filtering criteria.

\challenge{3}{Uncertain Completion.}
Eventually the agent arrives at a plausible interpretation of the telemetry's semantics, at which point it can answer the engineer's question or continue to investigate.  It is up to the agent to decide: continuing might uncover flaws in the interpretation or additional nuance; or it might simply delay the response without adding value.  Nothing signals which is the right choice; the agent must make this decision under uncertainty.
\looseness=-1

This tension is fundamental when investigation is on the critical path of answering engineers' queries: the agent is forced to balance the potential benefits of further investigation against the cost of increased latency.
In practice, agents often stop at the first plausible interpretation that passes cursory validation, as in our example.  The first interpretation will often miss important nuance, such as subpopulations or necessary filters.
By chance, the missing nuance might not invalidate the agent's answer to the engineer; however, \emph{every} table we have studied contains non-obvious pitfalls (\cref{appendix-data-nuances}).

\challenge{4}{Repeated Investigation.}
When the agent's session ends, all knowledge it has accumulated gets discarded.  For a service with hundreds of engineers and thousands of agent sessions per day, this results in repeated re-derivation of the same semantics, repeatedly paying significant latency and query cost.  Each session starts from scratch, so investigation strategies can diverge. Consequently different sessions may uncover different semantics, leading to inconsistent answers across sessions.

\subsection{Alternatives}
\label{sec:motivation:alternatives}
\label{sec:schemas-lack-semantics}
\label{sec:operational-knowledge}

\fakepara{Scripted Tasks.} Engineers can supply agents with initial context about the service and its telemetry, which can bootstrap or obviate the need for query-time exploration.  The most common form this guidance takes is \emph{runbooks} -- guides for diagnosing specific incident symptoms, containing decision trees and pre-canned queries.  Documentation can provide high-level service overviews and prosaic explanations of telemetry layouts, \eg tables to use, replicas to target.
Data catalogs and data-integration systems likewise organize metadata, descriptions, and mappings that could give agents this context~\cite{goods-sigmod16,ground-cidr17,lenzerini-data-integration}.
\looseness=-1

Such context is clearly desirable to avoid query-time exploration, but it comes at a cost to author, organize, and maintain~\cite{bernstein-haas-cacm08,rahm-bernstein}.
In practice, traditional guidance only covers common, high-value scenarios that can be identified \apriori, or provides only high-level overviews that generalize across tasks.  None of the services we study maintain comprehensive telemetry documentation or models, so outside of common scenarios, agents fall back on query-time exploration.

\fakepara{Standard Data Model.}
Query-time exploration would be less failure-prone if the physical telemetry data adhered to a single, well-documented, common data model.  In open source, shared conventions exist, such as the OpenTelemetry Semantic Conventions~\cite{otel-semconv}, Prometheus naming guidance~\cite{prometheus-naming}, and Application Insights Telemetry model~\cite{appinsights-telemetry-data-model}.

However, enforcing or retrofitting such a data model is infeasible.
Common conventions cover signals common to many services, such as HTTP requests, but cover little of the service-specific long tail.  The management overhead for developers to agree on a single coherent model is prohibitive.
Consequently, common telemetry data models are treated as best-effort conventions only, and most telemetry is left as-is in the form emitted by instrumentation.

%% file: listings/lst-mot-stamp-capacity.tex
\newsavebox{\capsamplebox}%
\newlength{\capnotesep}%
\setlength{\capnotesep}{0pt}%
\newcommand{\capsampletable}{%
\setlength{\tabcolsep}{2.5pt}%
\renewcommand{\arraystretch}{0.85}%
\begin{tabular}{@{}llllrl@{}l@{}}
\cmidrule[\heavyrulewidth]{1-6}
\textls[-30]{Snapshot} & \textls[-30]{Account} & \textls[-30]{Cluster} & \textls[-30]{VirtType} & \textls[-30]{SizeTB} & \textls[-30]{Placement} & \\
\cmidrule{1-6}
\textls[-10]{15:00} & \textls[-10]{ga-5b}  & \textls[-10]{eus-03} & \textls[-10]{None}       & \textls[-10]{0.01}      & & \\
\textls[-10]{15:00} & \textls[-10]{oa-5c}    & \textls[-10]{eus-09} & \textls[-10]{None}       & \textls[-10]{9.32}      &  &  \\
\textls[-10]{14:00} & \textls[-10]{ga-5b}  & \textls[-10]{eus-03} & \textls[-10]{None}       & \textls[-10]{0.01}      & & \\
\cmidrule{1-6}
\textcolor{gray}{\emph{\textls[-10]{15:00}}} & \textcolor{gray}{\emph{\textls[-10]{se-9d}}}  & \textcolor{gray}{\emph{\textls[-10]{eus-15}}} & \textcolor{gray}{\emph{\textls[-10]{Regional}}} & \textcolor{gray}{\emph{\textls[-10]{261256}}} & \textcolor{gray}{\emph{\textls[-100]{\{"clusters"}:[\ldots]\}}} & \makebox[0pt][l]{\makebox[\capnotesep][r]{\lstnote{1}}} \\
\cmidrule[\heavyrulewidth]{1-6}
\end{tabular}%
}%
\begin{figure}[t]%
\begin{subfigure}[b]{\columnwidth}%
\centering%
\scriptsize%
{\ttfamily
\savebox{\capsamplebox}{\capsampletable}%
\setlength{\capnotesep}{\dimexpr(\columnwidth-\wd\capsamplebox)/2+0.5pt\relax}%
\savebox{\capsamplebox}{\capsampletable}%
\makebox[\columnwidth][c]{\usebox{\capsamplebox}}%
}
\setlength{\tabcolsep}{4pt}%
\caption{\texttt{Accounts} example rows depicting 6 of 140 columns; rare \texttt{Placement} values shown in gray.}%
\vspace{3mm}%
\label{tab:capacity-rows}%
\end{subfigure}%
\newline%
\medskip%
\begin{subfigure}[b]{\columnwidth}%
\begin{lstlisting}[style=kqlmot]
{"name":"home", "tenants":[{"tenant":"ms-eus-15","share":62085}]}, (*@\hfill\lstnote{1}@*)
{"name":"landing", "tenants":[{"tenant":"ms-eus-03","share":7489}, ...]}
\end{lstlisting}
\caption{Regionalized accounts record cluster partition information as JSON within \texttt{Placement}.  Shown is \texttt{se-9d}, abridged from 16 total.}%
\label{fig:capacity-json}%
\end{subfigure}%
\newline%
\medskip%
\begin{subfigure}[b]{\columnwidth}%
\begin{lstlisting}[style=kqlmot]
let cluster = 'eus-03';
let latest = toscalar(Accounts | summarize max(Snapshot));
Accounts
| where Snapshot == latest and IsLive
| where Cluster == cluster
| summarize Accounts = count(), TiB = sum(SizeTB) (*@\hfill\lstnote{2}@*)
\end{lstlisting}
\caption{An agent's na\"{i}ve query misses regionalized accounts and reports 14 accounts and 0.1\,TiB on \texttt{eus-03}.}%
\label{fig:capacity-naive}%
\end{subfigure}%
\newline%
\medskip%
\begin{subfigure}[b]{\columnwidth}%
\begin{lstlisting}[style=kqlmot]
let cluster = 'eus-03';
let latest = toscalar(Accounts | summarize max(Snapshot));
let Live = Accounts | where Snapshot == latest and IsLive;
let Local = Live
    | where Cluster == cluster 
    | where VirtType != 'Regional'
    | summarize Accts = count(), TiB = sum(SizeTB); (*@\hfill\lstnote{2}@*)
let Spread = Live
    | where VirtType == 'Regional'
    | mv-expand grp = todynamic(Placement).clusters (*@\hfill\lstnote{3}@*)
    | mv-expand t = grp.tenants
    | where t.tenant == strcat('ms-', cluster) (*@\hfill\lstnote{4}@*)
    | summarize Accts = count(), TiB = sum(toreal(t.share));
union Local, Spread | summarize Accounts = sum(Accts), TiB = sum(TiB)
\end{lstlisting}
\caption{The correct query reports 90 accounts and 69{,}080\,TiB on \texttt{eus-03}.}%
\label{fig:capacity-correct}%
\end{subfigure}%
\vspace{-1mm}%
\caption{Queries to measure accounts and data on \texttt{eus-03} (\cf~\cref{sec:motivating-example-storage}).}%
\label{fig:capacity-queries}%
\vspace{-1mm}%
\end{figure}

%% file: sections/03-approach.tex
\section{Approach}
\label{sec:approach}

To address these challenges we have developed \sysname, a system that reduces the need for ad-hoc query-time exploration by directly supplying agents with knowledge of telemetry semantics.
That knowledge takes the form of \emph{semantic schemas}: a semi-structured representation that includes an inferred entity model and its mapping to the physical data.
For our earlier example, the schema documents:
\begin{itemize}[noitemsep,topsep=0pt,leftmargin=*]
\item \texttt{Accounts} is an hourly snapshot of global account state, with one row per account in each snapshot.
\item \texttt{SizeTB} records an account's total size across all clusters.
\item \texttt{Cluster} records an account's \emph{home cluster}.  A few accounts store data on additional clusters.  These are \emph{regionalized accounts}, indicated by \texttt{VirtType == \mbox{\textquotesingle Regional\textquotesingle}}.
\item \texttt{Placement} records the cluster shares for regionalized accounts as a JSON dict.  Within \texttt{Placement}, \texttt{tenant} identifies a cluster by prefixing its \texttt{Cluster} identifier with \texttt{ms-}.
\end{itemize}
Semantic schemas are a bolt-on addition for agents querying live data, providing context about telemetry semantics without altering the underlying database or querying interface.
\sysname's design centers on an \emph{offline} discovery pipeline that systematically analyzes a service and its telemetry to generate semantic schemas.
\looseness=-1

\subsection{Offline Discovery}

Telemetry semantics do not vary with every engineer's question; they change slowly over time and typically only in an additive manner.  Semantics can thus be discovered once and reused across multiple sessions.

Like query-time exploration, \sysname relies on agents to conduct offline discovery.  However, the offline setting immediately alleviates several challenges of~\cref{sec:motivation-challenges}.  It severs the core latency-completeness tension (\textbf{C3}) as the discovery agent is not constrained by a pending user query.  It eliminates repeated work (\textbf{C4}) as the cost of discovery is paid once, offline, and amortized across consumers.  Lastly, it reduces divergence for similar query-time tasks (\textbf{C4}) because all agents refer to the same semantic schemas and answers can be explained with direct reference to those recorded semantics.

Offline discovery entails a comprehensive investigation rather than selective exploration driven by a specific user query.  This shift informs our key insight to address the remaining challenges:
\looseness=-1

\fakepara{Key Insight.}  We can remove decision-making from the agent and lift it into the harness because the goal is now coverage.  Agents do not need to identify or improvise task-specific investigation strategies nor must they judge whether their exploration is complete.

\addvspace{1mm}
Our insight shapes \sysname's design as follows.  \sysname is a custom agent harness designed for offline discovery.  \sysname exposes heterogeneous data sources beyond just the data: source code, query logs, documentation, and precomputed statistical analyses (\textbf{C1}).  \sysname supplies guidance on the semantics to look for, how to identify them, and how to corroborate them across the data sources (\textbf{C2}).  Lastly, \sysname tracks agent actions, measures investigation progress, and prevents early termination (\textbf{C3}).  Together this results in systematic semantics discovery, because the agent is only responsible for what it already does well: interpreting the findings.

\subsection{Evidence Sources}
\label{sec:approach-sources}

\sysname{} draws on four complementary sources.
\textbf{Source code} shows where the data originates and the full space of what \emph{can} be emitted: emission conditions, value spaces, entity lifecycles, and data flow between emit sites.
\textbf{Documentation} holds the service architecture and deployment model: components, their relationships, and the vocabulary engineers use.
\textbf{Query logs} demonstrate query patterns and conventions that engineers have settled on, \eg the entities and columns that investigations center on, common filters for pruning irrelevant workloads or data, model entities that can only be parsed from free-text columns, and semantic intent through variable naming and comments.
\textbf{Data} remains indispensable for understanding runtime distributions.

All four sources are necessary.  For example, code states what can be emitted but not what reaches the table; query logs suggest conventions in aggregate but individual queries therein may be incorrect; documentation contextualizes the data but may be outdated or incorrect.  By taking the evidence sources together, a hypothesis derived from one source can be reinforced or refuted with another.  Adding evidence sources widens the scope and duration of an investigation.  In an offline setting without latency constraints this is permissible; at query time if such sources were available they would exacerbate the latency-completeness tension.
\looseness=-1

\subsection{Guided Investigation}
\label{sec:approach-guidance}

Regardless of a table's particular semantics, the same set of questions must be answered by an investigation, \eg what does one row describe, do some fields apply only to particular kinds of rows, how are related observations connected, etc.  Each such question corresponds to a \emph{semantic class} that describes some distinct aspect of a table's semantics and its mapping to an entity model.  Most can be answered using known effective strategies for gathering and interpreting evidence.  Rather than expecting an agent to independently identify these questions and improvise investigations, \sysname provides explicit guidance: for each semantic class, what to look for, how to conduct an investigation, and what to record.

For example, an agent can identify regionalized accounts through a straightforward sequence of observations: from precomputed analyses, \texttt{Placement} is rarely populated, at a similar rate to \texttt{VirtType} being \texttt{Regional}; it is also co-populated with another column (not shown).  The nested cluster assignments in \texttt{Placement} values match the service documentation's description of regionalized accounts, and prior queries demonstrate removing the \texttt{ms-} prefix to reconcile identifiers with clusters recorded elsewhere.  Regionalized accounts exemplify the \texttt{entity-overload} semantic class: an overloaded table with multiple entity types or subtypes, distinguished by some column conditions.  The strategy described above generalizes: identify conditionally populated columns; group co-populated columns; cross-reference with documentation to establish entity-level meaning; examine existing queries to normalize representations.  See~\cref{sec:appendix:handlers} for verbatim examples.

\sysname defines 37 semantic classes covering common cases (\cf~\cref{sec:appendix:handlers}).  We identified them systematically, in a separate effort to manually catalogue semantic heterogeneity~\cite{bergman-semantic-heterogeneity} in production telemetry (\cf~\cref{sec:appendix-semantic-questions}).  Classes may overlap; they are a practical organization rather than a fixed taxonomy.  These classes provide structure and guidance for most table semantics encountered in practice, while agents remain free to discover and record findings outside the predefined classes.
\looseness=-1

\subsection{Enforced Coverage}
\label{sec:approach-coverage}

Early termination is a common problem for agents~\cite{mast,web-agents-finish-fail}, one that worsens as the number of simultaneous objectives grows~\cite{many-if-eval,ifscale}.  In our setting this is especially problematic, since offline discovery is open-ended and aims at full coverage.  We cannot rely on the agent to judge completeness, so we instead rely on mechanical checks performed by the harness.  We call these checks \emph{obligations} and derive them from the aforementioned semantic classes; the harness prevents the agent from terminating until all obligations are fulfilled.

Each obligation applies to one semantic class and one subject, typically a named table, column, or value.  An obligation represents ``\emph{has the agent investigated this semantic class for this subject?}''.  To make this concrete, consider the semantic class for \emph{sentinel values} -- special values that represent defaults or missing data.  This semantic class establishes an obligation for each column: the agent must specify the sentinel values or flag none found.  Returning to our regionalized accounts example, the \texttt{entity-overload} semantic class establishes an obligation for the predicate \texttt{VirtType == \mbox{\textquotesingle Regional\textquotesingle}}, based on statistics showing it correlates with other columns being non-empty.
\looseness=-1

Obligations don't guarantee that an investigation is thorough, nor that the discovered semantics are correct.  Instead, they exist to prevent agents from overlooking tasks.
We only establish obligations for investigation outcomes, not for intermediate investigation steps.  This avoids over-constraining the agent, grants flexibility for it to choose how to investigate, and avoids prescribing potentially redundant work.

\subsection{Semantic Schemas}
\label{sec:approach-schemas}

\sysname persists discovered semantics in a \emph{knowledge graph}.
The knowledge graph must meet three requirements: retrieval by query-time agents; incremental construction during offline investigation; and independence between semantic classes, in both implementation and representation.

The full semantic schemas do not fit within one agent's context, so query-time agents must be able to search the knowledge graph for tables and columns pertaining to a question, then read the semantics of those and related tables and columns.
Agents should not need to anticipate which parts of the knowledge graph, \eg which semantic classes, are relevant.
In our example, agents answering a question about accounts must learn of \texttt{Placement} and regionalized accounts without knowing to ask for them.

Constructing semantic schemas is likewise not achievable in a single agent session; \sysname must build the knowledge graph incrementally, over many sessions.  Tables may change as workloads shift or code evolves, and \sysname must be able to update the affected parts of the knowledge graph.

Semantic classes describe the same tables and columns in different forms and at different granularities.  No single representation suits all semantic classes: prose is accommodating and easy for agents to author, but hard to verify; formal models (\eg OWL~\cite{owl}) support programmatic manipulation and verification, but a one-sentence finding may require a detailed model of the service.
Each class must therefore be free to define how its findings are represented.
Moreover, developers must be able to extend \sysname with a new class or change an existing class's representation without disturbing others.

The knowledge graph thus imposes only an overarching organization, around \emph{subjects} -- tables, columns, and other database objects -- and \emph{facts} -- findings about a subject, each expressed in a form dictated by its semantic class, \eg typed literals for sentinels, free-form prose for table descriptions.  Agents author and update facts as they discover them; \sysname organizes facts by subject; and query-time agents search across facts and retrieve them by subject, agnostic to semantic class.
\looseness=-1

%% file: sections/04-design.tex
\section{Design}
\label{sec:design}
\label{sec:design-overview}
\input{figures/fig-design-pipeline}

\sysname{}'s pipeline incrementally builds a knowledge graph of telemetry semantics; once complete, it is rendered into semantic schemas for use by downstream agents.  \sysname's key components are an agent harness to drive investigation sessions; a handler abstraction to represent semantic classes; precomputed analyses to serve as agent inputs; and a knowledge graph representation to store discovered facts.

\vspace{2mm}
\fakepara{Overview.}
\Cref{fig:design-pipeline} depicts \sysname's end-to-end pipeline, with excerpts for the \texttt{Accounts} table of~\cref{sec:motivating-example-storage}.

\vspace{2mm}
\begin{itemize}[noitemsep,topsep=0pt,parsep=0pt,partopsep=0pt,label={},leftmargin=0.45cm]
\item[\hspace{0mm}\circone]
An operator points \sysname at a \kusto{} cluster.  \sysname's \textbf{harness} catalogues the databases, tables, columns, and stored functions and instantiates \textbf{subjects} for each in the knowledge graph.
\item[\hspace{0mm}\circtwo]
The harness precomputes analyses for each subject: \textbf{data profiles} computed on live data and \textbf{usage patterns} mined from the cluster's query log.
The harness writes analysis results into the knowledge graph as properties of the relevant subjects.
\item[\hspace{0mm}\circthree]
Agent-driven \textbf{investigation sessions} perform the core semantics discovery.  Each investigation session uses one agent and targets a group of related subjects -- commonly a table and its columns.
\item[\hspace{0mm}\circfour]
A session's opening prompt combines precomputed analyses for the subjects (\circtwo), facts from any related subjects, and \textbf{guidance} for investigating different semantic classes.  \textbf{Handlers} encapsulate the different semantic classes.
\item[\hspace{0mm}\circfive]
Within a session the agent follows guidance and uses \textbf{investigation tools} to probe the four evidence sources.
\item[\hspace{0mm}\circsix]
The agent uses \textbf{authoring tools} to record facts that it discovers about the session's subjects.
\item[\hspace{0mm}\circseven]
When the agent returns, the harness checks \textbf{obligations} specified by the handlers.  The harness re-prompts the agent if any obligations are unfulfilled.
\item[\hspace{0mm}\circeight]
Once obligations are fulfilled, the harness runs a validation pass and re-prompts the agent to resolve inconsistencies.
\item[\hspace{0mm}\circnine]
Once the pipeline is complete, \sysname renders the graph into semantic schemas for downstream agents.
\end{itemize}

\subsection{Knowledge Graph}
\label{sec:design-graph}

\sysname's knowledge graph is a property graph~\cite{rodriguez2010constructions} with typed nodes and edges and semi-structured payloads on nodes.
Nodes are either subjects of semantics (\eg the \texttt{Accounts} table; its \texttt{Placement} column) or facts that describe semantics (\eg that \texttt{VirtType == \mbox{\textquotesingle Regional\textquotesingle}} marks regionalized accounts).
An edge between a subject and a fact associates the fact with that subject; an edge between two subjects connotes a relationship (\eg a table contains a column).  \sysname uses the latter to determine the order of investigation sessions (\circthree) and which related facts to include (\circfour).
\looseness=-1

Node and edge types are defined statically, \apriori, by the \sysname harness and handlers; types are not added or extended dynamically by agents.  \sysname's harness defines the base \texttt{subject} type and subtypes, \eg for database, table, column, value, stored function.  \sysname's harness defines the base \texttt{fact} type and handlers define \texttt{fact} subtypes.  Handlers represent different semantic classes (\cref{sec:approach-guidance}) so differ in which subject(s) they apply to, their payload shape, and their cardinality (\eg optional, required, repeatable).

\sysname's knowledge graph is compact because it is a distilled set of facts extracted by exploring, analyzing, and abstracting evidence.  It is not an indexed corpus of raw data.
\looseness=-1

\subsection{Semantics Handlers}
\label{sec:design-handler}

Each \sysname \emph{handler} encapsulates the concerns of one semantic class (\cref{sec:approach-guidance}). Handlers hook into \sysname's end-to-end pipeline at multiple points to specify: precomputed analyses; guidance; \texttt{fact} subtype(s); fact validation; agent obligations; and dependencies on other handlers.
\sysname is agnostic to handler implementation details, and it is easy to extend \sysname with new handlers or change existing ones (\cref{sec:approach-schemas}).
\Cref{sec:appendix:handlers} lists \sysname's current \numhandlers handlers.
\looseness=-1

\fakepara{Guidance.} Handlers provide free-form instructions, \eg what to look for: \emph{``specific column values whose meaning is non-literal''}; strategies to use: \emph{``check source code for field-initializer defaults''}; and worked examples: \emph{``common sentinels: \texttt{-1}, \texttt{``N/A''}, empty string''}.  The harness renders instructions in the opening prompt of each session (\circfour).
\looseness=-1

\fakepara{Authoring Facts.} Handlers define a payload schema, validation logic, and translation logic for converting payloads into facts.  When the agent invokes an authoring tool, it specifies the handler, a subject, and the handler-specific payload.  The harness resolves the target handler, checks its payload schema, invokes validation logic, translates the payload into facts, then persists them in the knowledge graph (\circsix).  Agents can also view, update, and delete facts for the session's subjects.

\fakepara{Obligations.} An obligation is a (handler, subject) pair.  Handlers create obligations at the start of a session based on the session's subjects.  Some handlers establish none; others do so conditionally, \eg \texttt{enums} creates obligations only for low-cardinality columns.  Obligations are only for progress-tracking; they do not restrict the agent from recording facts beyond those with obligations.
The agent meets obligations in two ways: if it authors a fact for the handler and subject, or if it invokes a special ``no-findings'' tool specifying the obligation.
The harness tracks obligation state during a session and re-prompts the agent for any missing (\circseven).
\looseness=-1

\fakepara{Dependencies.} Facts discovered for one subject can be useful input context for another, \eg general database context is useful before investigating any table in that database. Facts discovered by one handler can inform investigations for another, \eg low-level details like column value spaces and sentinels are useful to know before summarizing a column's high-level meaning.  Likewise it can be useful for two handlers to share the same session if they rely on similar evidence, since an investigation for one handler might surface semantics for the other.  To enable these cases, handlers can express dependencies.  \sysname's harness uses these dependencies to determine, respectively: in what order to investigate subjects; which pre-existing facts to input to each session; and which handlers to register to the same session.
\looseness=-1

\subsection{Precomputed Evidence}
\label{sec:design-precomputed-evidence}

In addition to text guidance, handlers can also precompute analyses (\circtwo).  This avoids relying on agents to manually improvise them during investigation sessions, which comes with correctness and efficiency concerns.  We list \sysname's precomputed evidence in~\cref{tab:design-precomputed-analyses} and summarize here:

\fakepara{Data profiles.} For each column we determine representative values, the fraction of rows populated, value statistics, numeric ranges and percentiles, value shape patterns, cardinality, and classification into common types (\eg GUID, time, HTTP status, message).  Across columns, we calculate co-occurrence statistics.  For all low-cardinality columns, we calculate conditional distributions of \emph{other} columns based on the low-cardinality column's value.
For our \texttt{Accounts} example, these profiles expose the relationship between \texttt{VirtType == \mbox{\textquotesingle Regional\textquotesingle}} and \texttt{Placement} (\circtwo).

\fakepara{Usage patterns.}
The database query log can expose common useful query patterns and conventions that are not evident from the data itself.
For example, statistics about commonly joined tables and columns can imply foreign key relationships, even though the database does not record or enforce them; similarly, common filtering patterns can reveal meaningful cohorts, such as non-production traffic exclusions, workload categories, and sentinel values.
To exploit this, we analyze the query log by deduplicating based on AST (sub-)structure then calculating query operator statistics, \eg common filter shapes, derived variables, parse expressions, literals and arguments, table and column co-occurrence, join keys and types (\cref{sec:appendix-querylog-analysis}).

\looseness=-1

%% file: figures/fig-design-pipeline.tex
\begin{figure*}[t]%
\centering%
\includegraphics[width=\textwidth]{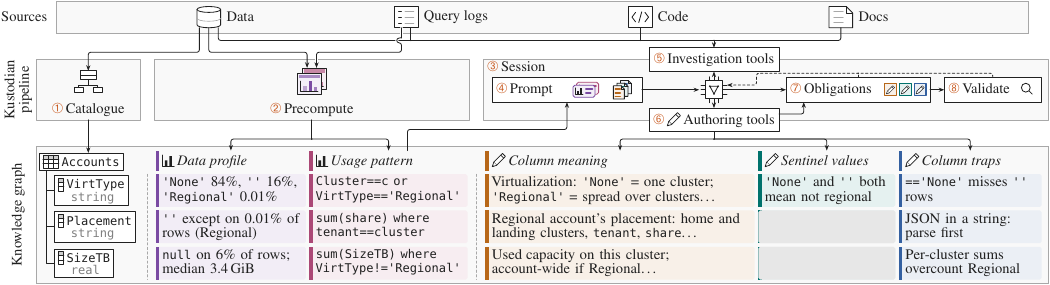}%
\caption{\sysname{}'s pipeline \circone instantiates subjects; \circtwo profiles data and query logs; and \circthree orchestrates agent sessions (\cref{sec:design-overview}).  We depict an example knowledge graph for \texttt{Accounts} (\cref{sec:motivating-example-storage}) showing facts for three column subjects, from two precomputed and three agent-authored handlers.}%
\label{fig:design-pipeline}%
\vspace{-1mm}%
\end{figure*}

%% file: sections/05-implementation.tex
\section{Implementation}
\label{sec:implementation}

\sysname{} is implemented in 75,000 lines of C\#, excluding tests.
We implement \numhandlers handlers with a median 120 LOC per handler.
Precomputed data profiles and usage patterns are 7,000 and 13,000 LOC respectively.

\fakepara{Pipeline.}
\sysname opens investigation sessions in dependency order, which defaults to cluster, database, then table order, followed by cross-table flows, \eg how a request moves across tables.  Most time is spent in table sessions.  Sessions can run in parallel where there are no inter-dependencies.
\looseness=-1

\fakepara{Investigation Sessions.}
\label{sec:impl-sessions}
\sysname's harness uses GitHub Copilot SDK for the model backend, tool dispatch, and the turn loop.
\sysname provides the session's system prompt, tools, and controls the session's outer loop by sending initial and follow-up messages.
The system prompt outlines the task, tool usage instructions, and gathers the per-handler instructions.  The initial message enumerates precomputed evidence from handlers, facts from handler dependencies, and session obligations.
The agent acts autonomously, invoking the investigation and authoring tools as needed.
When it returns, the harness checks obligations and re-prompts as necessary.  After obligations are satisfied the session runs a validation phase, described below, then ends.  An \texttt{abort} tool allows agents to signal failure; the harness will also abandon sessions on irrecoverable errors (\eg authentication failures) or when no progress is made on obligations after several re-prompts.

\fakepara{Tools.}
\cref{tab:impl-tool-surface} lists the tools available to an agent during investigation sessions.
We implement retrieval tools for each data source in-process, rather than via MCP, to allow direct interaction with the harness state.
Beyond \sysname-specific tools, agents can spawn subagents and have read-only filesystem tools.
Subagents enable parallel investigations; they inherit the session's context with a restricted toolset.
Filesystem tools enable the agent to read and search large spilled tool outputs.
Agents otherwise have no shell and no access to built-in SDK tools.

\input{tables/tbl-impl-tool-surface}

\input{tables/tbl-design-precomputed-analyses}

\fakepara{Execution.}
Investigating an entire database is a long-running task, as databases contain many hundreds of tables, each with tens or hundreds of columns.  Consequently, \sysname's pipeline is incremental, resumable, and updatable:
\begin{itemize}[noitemsep,topsep=2pt,leftmargin=*]
\item The knowledge graph is persisted in durable cloud storage, with progress and obligations computed from stored state, so an interrupted run resumes where it last stopped.
\item If the underlying database changes schema, or as the underlying service evolves, subjects in the knowledge graph can be invalidated and re-processed.  \sysname likewise supports adding new handlers to the pipeline and new fact types to the knowledge graph, and engineers can manually add, remove, or correct these in-place.
\item \sysname has low deployment overhead, as it primarily relies on existing infrastructure: input data sources are accessed through shared remote APIs, and backend LLMs are shared remote infrastructure.
\item \sysname can run as an ad-hoc or periodic job.
With many tables and few cross-table dependencies, \sysname readily parallelizes.
\end{itemize}

\fakepara{Citations.}
\sysname includes a best-effort mechanism for agents to report the provenance of facts and their investigation.
For any fact that the agent authors, and for any tool call it makes, the agent can cite preceding facts or tool calls that motivate it.
This is done with randomly-generated \emph{citation tokens}.
Every fact in the knowledge graph is automatically assigned a citation token when it is authored; likewise every tool call is recorded in a ledger and assigned a token.
To complement this, every tool accepts an optional \texttt{citations} argument, for the agent to pass those citation tokens as evidence motivating the tool call.

\fakepara{Consistency Validation.}
Agents can author inconsistent facts within a session, commonly arising when later evidence refines a fact that was authored earlier in the session.
After an investigation session completes, the harness triggers a follow-up consistency pass.
A separate agent reviews the authored facts and identifies: groups of facts that overlap in content; groups of facts that potentially conflict; and claims whose citations do not appear to support them.
Review sessions are short; they perform no investigation or authoring and only have tools to report their findings.
The findings from review sessions become new obligations for the original investigation session.  That agent must either revise the flagged facts or mark them as resolved without edits.

\fakepara{Precomputed Analyses.}
\label{sec:appendix-querylog-analysis}
\Cref{tab:design-precomputed-analyses} enumerates \sysname's precomputed analyses that are calculated over data and query logs.

\fakepara{Query-Log Analysis.}
\sysname leverages several AST-based deduplication and pattern-mining techniques to calculate querylog usage patterns.  First, in production we frequently see similar queries executed with different literals, e.g. by automation pipelines, in scripted workflows, and from copy-pasted examples.  We deduplicate these by hashing the AST with literals and lists erased, forming groups of like-structured queries.  In \appservice this reduces the volume from many millions of queries per day to some tens of thousands of unique ASTs.  We maintain the sets of literals that occur, which inform some of our analyses, e.g. to identify columns commonly used for template inputs.  The same deduplication technique applies to elements within a query, to allow deduplication across differently-shaped groups: operators, e.g. predicates of a filter; slices, e.g. the transformations of input columns to derive output variables; and subtrees, e.g. subqueries that input to a join.  Most of our analyses extract a particular structural pattern from queries, re-combine with the literal sets, trace back to source tables and columns for attribution, then calculate statistics and synthesize exemplars as output.

\fakepara{Consuming Semantic Schemas.}
\label{sec:impl:schema-querying-tools}
We implement two mechanisms for agents to consume semantic schemas.
The simpler mechanism renders the knowledge graph to plaintext files, organized per-table and per-database; these are compatible with off-the-shelf agent file tools, and are human readable.
The preferred mechanism, used in our evaluation, is a set of schema-querying MCP tools (\cref{tab:impl-schema-tools}).  These complement existing \kusto tools and render semantic schemas on demand from the knowledge graph: concept search identifies potentially-relevant subjects, and subject lookup retrieves a subject's facts and its related subjects.

\input{tables/tbl-impl-schema-tools}

%% file: tables/tbl-impl-tool-surface.tex
\providecommand{\us}{\_\discretionary{}{}{}}
\providecommand{\tname}[1]{\texttt{\textls[-100]{#1}}}
\providecommand{\tgthin}{\kern0.16667em\discretionary{}{}{}}
\providecommand{\targ}[1]{\texttt{\textls[-100]{\let\,\tgthin #1}}}
\providecommand{\tsig}[2]{\tname{#1}\targ{(#2)}}
\providecommand{\mainonly}{$\dagger$}
\providecommand{\hascite}{$\bullet$}
\newsavebox{\tgbox}
\newlength{\tglabw}\newlength{\tgbrw}\newlength{\tgwidth}
\newlength{\tgsig}\newlength{\tgdesc}\newlength{\tgmark}\newlength{\tgtmp}
\delimiterfactor=1000 \delimitershortfall=0pt
\settoheight{\tglabw}{\scriptsize\bfseries Ag}
\settodepth{\tgtmp}{\scriptsize\bfseries Ag}
\addtolength{\tglabw}{\tgtmp}
\settowidth{\tgbrw}{$\left[\rule{0pt}{120pt}\right.$}
\setlength{\tgwidth}{\dimexpr\columnwidth-\tglabw-\tgbrw-1pt\relax}
\setlength{\tgsig}{0.35\columnwidth}
\settowidth{\tgmark}{\mainonly}
\settowidth{\tgtmp}{\hascite}
\ifdim\tgtmp>\tgmark \setlength{\tgmark}{\tgtmp}\fi
\setlength{\tgdesc}{\dimexpr\tgwidth-\tgsig-6pt-2\tgmark\relax}
\newcommand{\toolgroup}[2]{%
  \global\setbox\tgbox=\hbox{%
    \begin{tabular}{@{}>{\raggedright\arraybackslash}p{\tgsig}@{\hspace{3pt}}>{\raggedright\arraybackslash}p{\tgdesc}@{\hspace{3pt}}p{\tgmark}@{}p{\tgmark}@{}}#2\end{tabular}}%
  $\vcenter{\hbox{\rotatebox[origin=c]{90}{\textbf{#1}}}}$ &
  $\left[\kern1pt\vcenter{\hbox{\usebox{\tgbox}}}\right.$ \\%
}
\begin{table}
\centering
\scriptsize
\setlength{\tabcolsep}{3pt}
\renewcommand{\arraystretch}{0.94}
\begin{tabular}{@{}c@{}l@{}}
\toprule
\toolgroup{Investigation}{
  \tsig{\kustoid\us query}{db\_url, \kql} &
  Query data or metadata & & \hascite \\
  \addlinespace[0.4ex]
  \tsig{\kustoid\us logs}{db\_url, text} &
  Search query logs for queries containing \targ{text} & & \hascite \\
  \addlinespace[0.4ex]
  \tsig{find\us service}{keywords} &
  Find services matching keywords & & \hascite \\
  \tsig{docs\us list}{service\_id} &
  List documentation for a service & & \hascite \\
  \tsig{docs\us search}{keywords} &
  Search internal documentation corpus & & \hascite \\
  \tsig{docs\us fetch}{page\_url} &
  Read the content of one page & & \hascite \\
  \addlinespace[0.4ex]
  \tsig{find\us repo}{keywords} &
  Find repositories matching keywords & & \hascite \\
  \tsig{search\us repos}{filter} &
  Search file content across repositories & & \hascite \\
  \tsig{repo\us list}{repo\_id,\,glob?} &
  List a repository, with optional path glob & & \hascite \\
  \tsig{repo\us grep}{repo\_id,\,pattern} &
  Grep files in a repository & & \hascite \\
  \tsig{repo\us read}{repo\_id,\,path} &
  Read a source file from a repository & & \hascite \\
}
\addlinespace[0.8ex]

\toolgroup{Authoring}{
  \tsig{author}{subject,\,handler,\,fact} &
  Author a fact & \mainonly & \hascite \\
  \tsig{delete}{subject,\,handler,\,id?} &
  Delete a fact & \mainonly & \\
  \tsig{read}{subject,\,handler,\,id?} &
  Read facts for a given handler and subject & & \\
  \tsig{related}{subject} &
  List related subjects and their status & & \\
}
\addlinespace[0.8ex]

\toolgroup{Obligations}{
  \tsig{close}{handler,\,subject[]} &
  Indicate obligations are complete & \mainonly & \\
  \tsig{status}{subject[]} &
  List obligations for the given subjects & \mainonly & \\
  \tsig{abort}{reason} &
  Abort the session due to persistent problems & \mainonly & \\
}
\addlinespace[0.8ex]

\toolgroup{SDK}{
  \tsig{view}{path, range?} &
  Read a file in the session working directory & & \\
  \tsig{grep}{pattern, paths?, args?} &
  Grep files in the session working directory & & \\
  \tsig{task}{prompt} &
  Spawn an investigator subagent & \mainonly & \\
}
\bottomrule
\end{tabular}\\%
\targ{?} \hspace{0.25mm} optional arguments
\hspace{3mm}
\mainonly{} \hspace{0.25mm} unavailable to subagents
\hspace{3mm}
\hascite{} \hspace{0.25mm} accepts citation tokens%
\caption{Tools available to agent investigation sessions.}
\label{tab:impl-tool-surface}
\end{table}

%% file: tables/tbl-design-precomputed-analyses.tex
\begin{table*}[t]
\centering
\footnotesize
\classgroupinit{\textwidth}
\setlength{\cglast}{\dimexpr\cginner-8pt-0.18\textwidth-0.14\textwidth\relax}
\classgroupcols{@{}>{\raggedright\arraybackslash}p{0.18\textwidth}@{\hspace{4pt}}>{\raggedright\arraybackslash}p{0.14\textwidth}@{\hspace{4pt}}>{\raggedright\arraybackslash}p{\cglast}@{}}
\begin{tabular}{@{}c@{}l@{}}
\toprule
\classgrouphead{Analysis & Subject & Description \\}
\midrule
\classgroup{Data profiling}{
\textbf{Data volume and freshness} & table & Row count, most recent ingestion, and ingestion cadence. \\
\textbf{Column population} & column & Populated counts and percentages. \\
\textbf{Cardinality and growth} & column & Distinct-value estimates, a coarse cardinality classification, and whether cardinality grows over time. \\
\textbf{Observed values} & column (low cardinality) & Example values and value-frequency distributions for low-cardinality columns. \\
\textbf{Numeric distributions} & column (numeric) & Minimum, maximum, mean, and percentiles. \\
\textbf{Placeholder values} & column & Frequencies of a fixed catalogue of known sentinel values. \\
\textbf{String value shapes} & column (string) & Recurring alphanumeric patterns observed, \ie by reducing digit and letter runs while preserving punctuation. \\
\textbf{Normalisation collisions} & column (string) & Distinct counts before and after lower-casing, whitespace trimming, and both. \\
\textbf{Dynamic values} & column (dynamic) & Object, array, or scalar shape; object-key frequencies and types; array lengths and distinct-element counts. \\
\textbf{Dead and constant columns} & column & Identifies empty or single-valued columns. \\
\textbf{Batches and snapshots} & column (low cardinality) & Value sets that change slowly over time, \ie low cardinality but different over different windows  \\
\textbf{Uniqueness and row keys} & column & Groups of columns that together form a unique key, and statistics about groups. \\
\textbf{Datetime profiles} & column (datetime) & Observed range, median lag relative to the profiling time axis, and rounding granularity. \\
\textbf{Co-populated columns} & column & Columns frequently co-populated on the same rows and measured frequencies. \\
\textbf{Co-populated values} & column & Recurring populated/empty value signatures across sparse columns, with counts and frequencies. \\
\textbf{Conditional population} & column (low cardinality) & Likelihood other columns are populated when a target column has a specific value. \\
}
\addlinespace
\classgroup{Query-log analyses}{
\textbf{Usage frequency and diversity} & database, table, function & Daily query counts for each subject, total and deduplicated by AST shape. \\
\textbf{Filter patterns} & column & Recurring single-column predicate shapes, literal variations, and occurrence counts. \\
\textbf{Parameterized templates} & column & Columns frequently associated with input literals (inline or parameterized), templatized query operators demonstrating input patterns. \\
\textbf{Column transformations} & column & Recurring expressions over one base column, output names, and literal variations. \\
\textbf{Derived column slices} & column & Derivation expressions, types, and transformation chains connecting base columns to query outputs. \\
\textbf{Parse patterns} & column & Observed parsing operations, preceding string-filter context, and examples. \\
\textbf{Direct joins} & table, column & Observed joins and lookups on base-column keys, join kinds, and query and query-shape counts. \\
\textbf{Derived-key joins} & table, column & Observed joins on computed keys, the expressions deriving each key, and their frequencies. \\
\textbf{Table co-occurrence} & table & Tables used together through joins, unions, lookups, or generic co-reference, with frequencies. \\
\textbf{Table--function co-occurrence} & table, function & Stored functions and tables that frequently appear together in queries. \\
}
\bottomrule
\end{tabular}
\caption{Precomputed analyses that are supplied as input to \sysname's investigation sessions.}
\label{tab:design-precomputed-analyses}
\vspace{5mm}
\end{table*}

%% file: tables/tbl-impl-schema-tools.tex
\providecommand{\us}{\_\discretionary{}{}{}}
\providecommand{\tname}[1]{\texttt{\textls[-100]{#1}}}
\providecommand{\tgthin}{\kern0.16667em\discretionary{}{}{}}
\providecommand{\targ}[1]{\texttt{\textls[-100]{\let\,\tgthin #1}}}
\providecommand{\tsig}[2]{\tname{#1}\targ{(#2)}}
\begin{table}[t]%
\centering%
\footnotesize%
\setlength{\tabcolsep}{3pt}%
\renewcommand{\arraystretch}{0.94}%
\begin{tabular}{@{}p{0.4\columnwidth}p{0.55\columnwidth}@{}}
\toprule
\tsig{find}{intent, scope?, limit?} &
  Semantic search for a natural-language intent, returning subjects and snippets; optionally restricted to a scope (e.g. a database or table) \\
\tsig{search}{query, scope?,  limit?} &
  Plaintext search over schema text, returning subjects and snippets; optionally restricted to a scope (e.g. a database or table) \\
\tsig{info}{subject} &
  Overview of facts and relationships that exist for a subject \\
\tsig{details}{subject, filter?} &
  Full fact details about a subject from the semantic schema, with optional filters to specific fact types \\
\bottomrule
\end{tabular}\\%
\targ{?} \hspace{0.25mm} optional arguments%
\caption{Schema-querying tools offered to query-time agents.}%
\label{tab:impl-schema-tools}%
\end{table}

%% file: sections/06-evaluation.tex
\section{Evaluation}
\label{sec:evaluation}

We evaluate how effectively \sysname enables agents to answer questions about a service's operational state and behavior.
We compare the same answering agent with and without access to semantic schemas, then examine two alternatives: giving the agent the underlying evidence at query time; and giving it existing troubleshooting guides.
Our evaluation asks:
\begin{itemize}[noitemsep,topsep=2pt,leftmargin=*]
    \item Do semantic schemas improve answer correctness?
    \item Do agents consistently produce the same answer to the same question?
    \item How do schemas impact the time and resources needed to answer a question?
    \item Can agents obtain comparable answers by consulting raw evidence or troubleshooting guides at query time?
\end{itemize}

\subsection{Experimental Setup}

\fakepara{Services.}
We evaluate \sysname on three production services: \azureappservice hosts web applications, \azurenetworking operates the datacenter network, and \azurestorage stores customer data.
All three expose their telemetry through \kusto.

\newcommand\baselineagent{Baseline\xspace}
\newcommand\sysnameagent{\sysname}
\newcommand\guidanceagent{Runbooks\xspace}
\newcommand\baselineplusplus{Baseline++\xspace}

\fakepara{Agents.}
We evaluate four configurations.  The {\textbf{\baselineagent}} agent has \kusto access: it can only inspect database metadata and query data.  The {\textbf{\sysnameagent}} agent can also look up semantic schema content through the schema-querying tools (\cf~\cref{sec:impl:schema-querying-tools}).  We introduce two further configurations in \cref{sec:eval-guidance,sec:eval-runtime}: \textbf{\baselineplusplus} has \kusto access plus tools for reading documentation, query logs, and source code; \textbf{\guidanceagent} has \kusto access plus tools for reading engineer-authored runbooks.

\fakepara{Questions.} We construct a dataset of 285 questions: 99 for \azureappservice, 66 for \azurenetworking, and 120 for \azurestorage.  The following is an example from the \azurestorage dataset, similar to our decommissioning example (\Cref{sec:motivating-example-storage}):

\begin{examplequote}
I'm working a storage cluster capacity issue. At 00:00 UTC on November 16, 2026, which other clusters stored data on eus-02's extent nodes? For each of those clusters, how many TiB of its data were stored there?
\end{examplequote}

We aimed at questions that are meaningful and representative of real-world troubleshooting tasks across a range of operational scenarios.  We selected high-impact historical incidents and runbooks for common diagnosis tasks, then authored questions that an engineer might ask in those situations, subject to two constraints: the questions are new, \ie not directly lifted from the incident report or runbook; and they do not entail direct lookups of specific IDs, as these are trivial and do not require reasoning over the telemetry.  We manually authored all questions without seeing the semantic schemas, and we evaluate a \sysname version from before the dataset was authored.  Further examples can be found in~\Cref{sec:appendix-qa-examples}.

\fakepara{Answers.} Each question specifies the required JSON shape that its answer must take.  For example, for the above capacity question, an answer must specify a \texttt{clusters} list; each element needs \texttt{cluster} and \texttt{data\_tib} fields.  Questions can also specify tolerances for scoring answers, \eg \texttt{clusters} is an unordered list and evaluated with set equality.

\fakepara{Runner.} To evaluate agents we implemented a simple question-answering harness using Copilot SDK.  The harness creates an agent session, configures the appropriate tools for the agent as specified above, then prompts the agent with the question.  The harness also dynamically constructs an answer-submission tool that matches the question's answer shape.  The agent runs autonomously until it submits an answer through this tool.  This approach forces the agent to return a structured answer and enables the harness to then score answers deterministically against a reference answer.

\fakepara{Models.}  For our three target services we generate semantic schemas offline using Claude Opus 5.5 at high reasoning effort.  Unless otherwise stated, the answering model is GPT-6.1 Sol at medium reasoning effort.

\subsection{Correctness and Cost}
\label{sec:eval-correctness}
\input{figures/fig-exp-qa-conditions}

We begin by analyzing \baselineagent and \sysnameagent, and defer discussion of \guidanceagent and \baselineplusplus until later.

\fakepara{Correctness.}
\Cref{fig:exp-qa-conditions-a} shows the rate of correct answers for each agent, with 4 repetitions per question.
Across all questions, \sysnameagent answers 82.8\% of attempts correctly, compared with 27.5\% for \baselineagent.
\sysnameagent improves correctness on every service, with the largest improvement for \azurestorage, from 19.4\% to 86.7\%.

\fakepara{Latency and Cost.}
\Cref{fig:exp-qa-conditions} plots four performance metrics: \hyperref[fig:exp-qa-conditions-b]{(b)} answer latency; \hyperref[fig:exp-qa-conditions-c]{(c)} the number of database queries issued; \hyperref[fig:exp-qa-conditions-d]{(d)} cumulative database CPU time spent executing those queries, which can exceed response latency due to DBMS parallelization; and \hyperref[fig:exp-qa-conditions-e]{(e)} AIU, the cost of the backend LLM.
\looseness=-1

\sysnameagent improves on latency and backend database load metrics, at a small increase in model usage.  \sysnameagent reduces median answer latency from 72 to 64 seconds ($-$11\%), database queries from 20 to 6 ($-$70\%), and CPU load from 7.2 to 4.3 seconds ($-$40\%).  This reduced database load is not surprising; \sysname reads semantics from its schemas instead of exploring data, and only incurs database load to execute queries needed to compute and validate the answer.
Schema content consumes slightly more context tokens, resulting in increased model AIU (+21\%).

\fakepara{Database Load.} At the tail, \sysname substantially reduces excessive database CPU load from na\"{i}ve or poorly chosen exploratory queries: the \emph{total} database load of \sysnameagent was only 9\% of \baselineagent's.  This reduction stemmed mostly from 36 \baselineagent queries that consumed more than $10^4$ CPU-seconds each, with the largest reaching 298,573; together those 36 queries accounted for 70\% of \baselineagent's total database CPU time.  By contrast, \sysnameagent's most expensive database query across all attempts was 4,001 CPU-seconds.

\fakepara{Cost of correct answers.}
On questions where both \baselineagent and \sysnameagent give correct answers, \sysname's answers take 34\% less time, issue 4\texttimes{} fewer database queries, and use 37\texttimes{} less database CPU, at approximately the same model usage (0.99\texttimes{} AIU).
 We posit two possible interpretations: if \baselineagent explores more, it is more likely to answer correctly; conversely, if \baselineagent settles for an early plausible interpretation, it is more likely to be wrong.  By contrast, \sysnameagent succeeds or fails based on its schema interpretation, which has a more predictable impact on cost.

\fakepara{Consistency.}
\phantomsection\label{sec:eval-consistency}
An agent is consistent if it gives the same answer for every attempt at a question (\textbf{C4}).
\Cref{fig:exp-qa-consistency} shows that \sysnameagent is more consistent than \baselineagent: only 11.9\% of questions have inconsistent answers, compared with 31.6\% for \baselineagent.  \sysnameagent is consistently \emph{correct} for 76.5\% of questions, compared to only 14.0\% for \baselineagent.
However, \sysnameagent is not uniformly better: it answers 8 questions correctly less often than \baselineagent.

\input{figures/fig-exp-qa-consistency}

\subsection{Runbooks}
\label{sec:eval-guidance}
We now compare \sysnameagent to the \guidanceagent agent, which leverages runbooks as a source of knowledge in addition to query-time exploration.
Each service offers a corpus of runbooks, each having several thousand files and many tens of MB of content.  These runbooks contain relevant but inexact information for the questions in our dataset: the runbooks informed the scenarios for authoring our questions, but we required new questions that weren't verbatim answered in the runbooks.  Thus it is still up to the agent to infer semantics from the runbooks and by further exploring the data.

\guidanceagent improves correctness only slightly (\cref{fig:exp-qa-conditions}): it answers 31.7\% of attempts correctly, a 15\% relative improvement over \baselineagent, but still 2.6\texttimes{} fewer than \sysnameagent.
\guidanceagent requires less database exploration than \baselineagent, with 27\% fewer queries and 30\% less CPU per attempt; yet since some exploration is still needed, it still has 2.6\texttimes{} more queries and 7.9\texttimes{} more CPU than \sysnameagent.  Its latency and model usage are almost unchanged from \baselineagent's ($-$5\% each).
\looseness=-1

Runbooks mainly help the agent find relevant tables: every attempt read the runbooks, with a median of 7 searches and file reads, and 62\% of attempts used them to find the correct table(s).  Those attempts were more likely to answer correctly (36.0\%) than those that did not (24.5\%).

\subsection{Query-Time Exploration Sources}
\label{sec:eval-runtime}
We now ask whether the \baselineagent agent benefits from reading the additional data sources that \sysname's pipeline uses: query logs, documentation, and source code.
We configure \baselineplusplus with access to these sources, using the same tools and base-prompts used by \sysname's pipeline.
\looseness=-1

\Cref{fig:exp-qa-conditions-a} shows that \baselineplusplus answers 42.5\% of attempts correctly --- more than either \baselineagent or \guidanceagent, but still about half as often as \sysnameagent.  Like \baselineagent,  it explores at query time, and answers 25.6\% of questions inconsistently.  Like \guidanceagent, the additional sources reduce database load, with 17\% fewer queries and 34\% less CPU.
\looseness=-1

The modest gain in correctness suggests that simply having access to more evidence at query time is insufficient, because the agent still faces the trade-off between exploring thoroughly and responding promptly (\textbf{C3}), and additional data sources enlarge the space of possible investigations (\textbf{C2}).

\input{figures/fig-exp-qa-sources}
\fakepara{Data Source Impact.}
Every attempt searched the query log; 62\% also consulted documentation, 39\% also searched source code, 37\% used all three, and 35\% used neither documentation nor source code.
To understand the relative improvement of each data source, we estimate effects as follows:
\begin{itemize}[noitemsep,topsep=1pt,leftmargin=5mm]
\item \textbf{Query Log:} every attempt consulted the query log, so we compare attempts that consulted nothing else with \baselineagent's attempts at the same questions.
\item \textbf{QLog+Docs and QLog+Code:} on questions where some attempts consulted the data source and others did not, we compare the two groups of attempts.
\item \textbf{All Three:} we compare attempts that consulted all three sources with \baselineagent's attempts at the same questions.
\end{itemize}

\Cref{fig:exp-qa-sources} shows that each data source is associated with higher correctness, but none approaches \sysnameagent.  The query log adds 7.7 percentage points over \baselineagent.  Attempts that also consulted documentation or source code gain a further 7.9 and 16.5 points, but make investigations slower and costlier.
Using all three almost doubles correctness, to 52.4\% from 27.2\%.

\subsection{Answering Model}
\label{sec:eval-model-effort}

We next evaluate whether a stronger model or increased reasoning can substitute for semantic schemas, and whether weaker models benefit from them.
For each configuration, we run one attempt per question for \baselineagent and \sysnameagent.
\looseness=-1

\input{figures/fig-exp-qa-effort}

\fakepara{Reasoning effort.}
We evaluate high-, medium-, and low-capability model pairs (Opus 5.5 and GPT-6.1 Sol; Sonnet 5.5 and GPT-6.1 Terra; Haiku 5.5 and GPT-6 Luna) at efforts from \texttt{low} to \texttt{xhigh}. We omit \texttt{max} for all models as \baselineagent sessions repeatedly ran past 30 minutes.

\Cref{fig:exp-qa-effort} plots correctness against median model usage, latency, and database CPU.
For \baselineagent, increased reasoning for any given model translates into more correct answers, but at a high cost: from \texttt{low} to \texttt{xhigh}, Opus improves from 33.0\% to 73.7\% (2.2\texttimes), but its median latency grows 2.7\texttimes{} and its database CPU 9.8\texttimes.
Semantic schemas achieve as  but at lower cost: for five of the six models, \sysnameagent at \texttt{low} is more accurate than \baselineagent at \texttt{xhigh}, and for Opus it comes within two points.
Higher reasoning effort also helps \sysnameagent, which reaches 89.8\% with Opus at \texttt{xhigh}.  Overall, \sysnameagent answers faster and with less database CPU for every model and effort.

\fakepara{Pareto Frontier.}
\Cref{fig:exp-qa-effort} also depicts the Pareto frontiers for \baselineagent and \sysnameagent, connecting their Pareto-optimal model and effort configurations.  At any budget reached by both agents,\sysnameagent is more accurate than \baselineagent, by up to 61, 83, and 86 points at low AIU, latency, and database CPU budgets respectively; this narrows to 16 points at the highest budgets.
Conversely, between \sysnameagent's worst correctness (47.7\%) and \baselineagent's best (73.7\%), \sysnameagent can achieve any target correctness using at most 9\% of the AIU, 29\% of the latency, and 4.5\% of the database CPU that \baselineagent needs.
\looseness=-1

\input{figures/fig-exp-qa-model}

\fakepara{Answering model.}
We next fix reasoning effort at \texttt{medium} and vary the answering model across 15 models.
\Cref{fig:exp-qa-model} shows that semantic schemas influence correctness and performance more than model choice.  With schemas, every model answers between 26 and 54 percentage points more questions correctly, with lower latency; we observe similar trends for median and p95 database CPU.  The highest-performing \baselineagent model is Opus 5.5 at 58.2\%; 12 of the 15 models exceed this when using schemas.  The effect on model usage varies: from $-$52\% median AIU for Sonnet 5 to +33\% for GPT-6.1 Sol, suggesting that while schema content adds tokens to the agent's context, it saves tokens by avoiding exploration, and different models balance these effects differently.

\subsection{Schema Generation Cost}
\label{sec:eval-cost}

\Cref{fig:exp-schema-generation} reports the cost of table-level agent sessions for generating semantic schemas.  Each data point represents the latency and model usage needed to fully document a single table.  The median table took 55.5 minutes to generate and 988 AIU, while costing a mean 2,249 seconds of database CPU.

Generating a semantic schema is significantly more expensive than answering a single question.  However, since \sysname generates semantic schemas offline, this one-time cost is amortized over all subsequent questions about the table.  Updating a schema once generated is a cheaper delta that is only needed when the underlying table or its source changes.

\input{figures/fig-exp-schema-generation}

%% file: figures/fig-exp-qa-conditions.tex
\begin{figure}[tbp]
  \centering
  \includegraphics[width=\columnwidth]{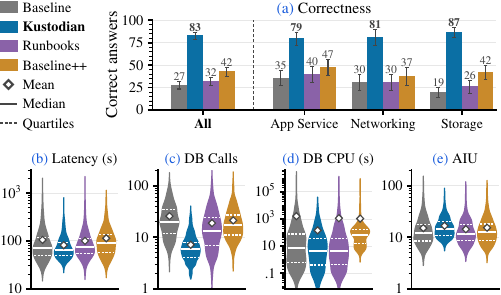}%
  {\phantomsubcaption\label{fig:exp-qa-conditions-a}}%
  {\phantomsubcaption\label{fig:exp-qa-conditions-b}}%
  {\phantomsubcaption\label{fig:exp-qa-conditions-c}}%
  {\phantomsubcaption\label{fig:exp-qa-conditions-d}}%
  {\phantomsubcaption\label{fig:exp-qa-conditions-e}}%
  \caption{Correctness \hyperref[fig:exp-qa-conditions-a]{(a)} and per-attempt cost \hyperref[fig:exp-qa-conditions-b]{(b--e)} of four agent configurations on 285 production telemetry questions (\cref{sec:eval-correctness}) using GPT-6.1 Sol, \texttt{medium} reasoning.  Error bars in \hyperref[fig:exp-qa-conditions-a]{(a)} show 95\% confidence intervals.  Violin plots in \hyperref[fig:exp-qa-conditions-b]{(b--e)} show distribution shape.}
  \label{fig:exp-qa-conditions}
\end{figure}

%% file: figures/fig-exp-qa-consistency.tex
\begin{figure}[tbp]
  \centering
  \includegraphics[width=\columnwidth]{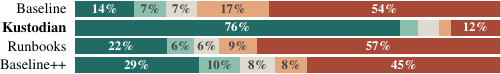}
  \caption{Answer consistency (\cref{sec:eval-consistency}). Each question is attempted four times; segments show correct answers per question: \swatch{consist4}~4, \swatch{consist3}~3, \swatch{consist2}~2, \swatch{consist1}~1, \swatch{consist0}~0.  Middle segments (\swatch{consist3}\swatch{consist2}\swatch{consist1}) are questions where the agent is inconsistent, \ie it only sometimes answers correctly.}
  \label{fig:exp-qa-consistency}
\end{figure}

%% file: figures/fig-exp-qa-sources.tex
\begin{figure}[tbp]
  \centering
  \includegraphics[width=\columnwidth]{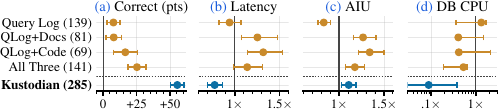}%
  {\phantomsubcaption\label{fig:exp-qa-sources-a}}%
  {\phantomsubcaption\label{fig:exp-qa-sources-b}}%
  {\phantomsubcaption\label{fig:exp-qa-sources-c}}%
  {\phantomsubcaption\label{fig:exp-qa-sources-d}}%
  \caption{Effect of each data source on correctness and cost, for questions where the comparison is possible (\cref{sec:eval-runtime}); question counts in parentheses. Costs are ratios of totals; error bars are 95\% confidence intervals. \sysnameagent's effect over \baselineagent is included for reference.}
  \label{fig:exp-qa-sources}
\end{figure}

%% file: figures/fig-exp-qa-effort.tex
\begin{figure*}[tbp]
  \centering
  \includegraphics[width=\textwidth]{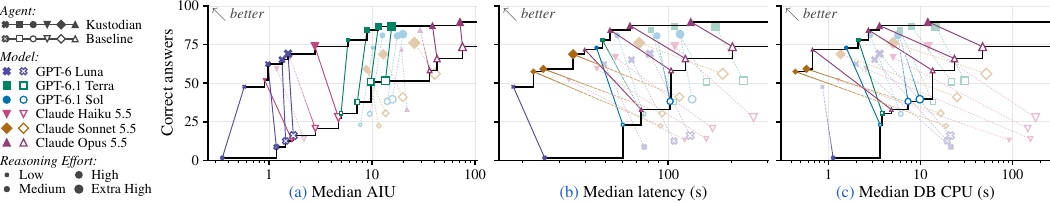}%
  {\phantomsubcaption\label{fig:exp-qa-effort-a}}%
  {\phantomsubcaption\label{fig:exp-qa-effort-b}}%
  {\phantomsubcaption\label{fig:exp-qa-effort-c}}%
\caption{Correctness vs. cost by reasoning effort (\cref{sec:eval-model-effort}). We depict the pareto frontiers for \baselineagent and for \sysname.  As a visual aid, lines pair \baselineagent and \sysnameagent at the same model and effort.
Each correctness value has a 95\% confidence interval of at most $\pm$6 points.}
\label{fig:exp-qa-effort}
\end{figure*}

%% file: figures/fig-exp-qa-model.tex
\begin{figure}[tp]%
\centering%
\includegraphics[width=\columnwidth]{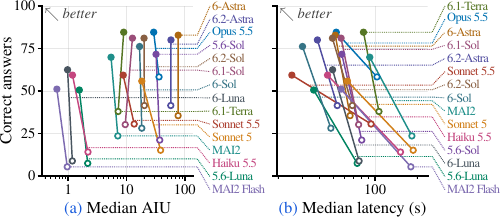}%
  {\phantomsubcaption\label{fig:exp-qa-model-a}}%
  {\phantomsubcaption\label{fig:exp-qa-model-b}}%
  \caption{Correctness vs. cost by answering model (\cref{sec:eval-model-effort}).  As a visual aid, solid lines pair \hollowmarker\baselineagent and \filledmarker\sysnameagent for each model.  Each correctness value has a 95\% confidence interval of at most $\pm$6 points.}
  \label{fig:exp-qa-model}
\end{figure}

%% file: figures/fig-exp-schema-generation.tex
\begin{figure}[tbp]
  \centering
  \includegraphics[width=\columnwidth]{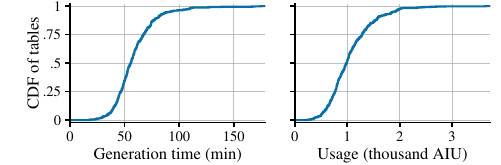}
  \caption{Cost to generate table-level semantic schemas using Claude Opus 5.5 at \texttt{high} effort.}
  \label{fig:exp-schema-generation}
\end{figure}

%% file: sections/07-related-work.tex
\section{Related Work}
\label{sec:related}

\fakepara{Enterprise Knowledge.}
\label{sec:related:knowledge}
Interpreting enterprise data requires knowledge that the data itself does not contain, such as undocumented characteristics, conventions, and assumptions~\cite{kandel-vast12}.
Semantic heterogeneity broadens the scope of this requirement~\cite{hull1997managing}.
Even intentionally designed enterprise warehouses accumulate ``rot'' as schemas evolve over time, such as opaque names, overlapping columns, and undocumented meanings~\cite{stonebraker-realworld-text2sql}.
Production telemetry is a more extreme case of heterogeneity: its schemas are induced by instrumentation, so they lack a designed starting point at all (\cf~\cref{sec:motivation-challenges}).
\looseness=-3

Data catalogs and context services organize this knowledge for reuse~\cite{goods-sigmod16,ground-cidr17}.
They record metadata, provenance, usage, and descriptions, but depend largely on applications and users to supply the meanings.
Data integration and context interchange go further, making mappings and source assumptions explicit so that queries can span heterogeneous sources~\cite{lenzerini-data-integration,goh-context-interchange}.
These models can express many telemetry inconsistencies, but someone must first author them, and integration is a well-known source of manual effort and cost~\cite{bernstein-haas-cacm08,rahm-bernstein, kharlamov-jws17-statoil}.
\looseness=-3

Profiling, query-log mining, and source analysis can derive useful information automatically~\cite{abedjan2015profiling,pharos-query-schema,xu-sosp09-console-logs}, and recent systems use both raw analysis results and LLM-generated summaries of them~\cite{chess,chen2025sqlbot,shkapenyuk-metadata,gwimm2026harness,autoddg-arxiv25}.
However, these analyses provide evidence of patterns rather than the semantics themselves; identifying the underlying semantics across many pieces of evidence still requires investigation, interpretation, and validation, usually by domain experts~\cite{abedjan2015profiling}, and a single semantic rule is typically far more concise than the evidence needed to infer it.  Moreover, messy data and noisy workloads make raw evidence individually less reliable.
\looseness=-1

Benchmark and synthetic databases can hide data idiosyncrasies that are common in production systems, \eg by repairing schemas~\cite{spider} or standardizing names and units~\cite{openrca}.  These idiosyncrasies are not unique to the telemetry we study (\cf~\cref{sec:motivation}), and other enterprise warehouses likewise span thousands of tables and tens of thousands of columns with abbreviated, domain-specific names~\cite{floratou2024nl2sql}.  Correspondingly, on databases drawn from real deployments, task accuracy drops sharply~\cite{kaggledbqa,beaver}.
\sysname's focus is not to build a corpus of raw evidence, nor to summarize it, but to derive the semantics from it.  This requires corroborating across sources and distilling semantics -- a step that prior approaches omit or leave to humans.
\looseness=-1

\fakepara{LLM-Based Querying.}
\label{sec:related:querying}
Prior work has used LLMs to generate descriptions of datasets and databases~\cite{autoddg-arxiv25,nagarajan2026dbautodoc,hooshmand2026tytan}, tables~\cite{nl2kql,chen2025sqlbot,pneuma-sigmod25}, columns~\cite{shkapenyuk-metadata,autoddg-arxiv25}, and queries~\cite{gwimm2026harness}.
These descriptions inherit the limits of their evidence: DBAutoDoc~\cite{nagarajan2026dbautodoc}, for instance, checks proposed keys using value overlap, which suggests but does not establish a relationship.
\looseness=-3

Text-to-SQL is a prominent application of LLMs~\cite{spider,bird}.  Recent works commonly follow a two-stage design: build a corpus of context, then use it to answer questions~\cite{nl2kql,chen2025sqlbot,pneuma-sigmod25}.
The query-time stage typically retrieves context relevant to the question, then uses the LLM to interpret the context and generate candidate queries~\cite{chess,chase-sql}.
\looseness=-1

Many of these systems still rely on human-provided semantics and descriptions to interpret the data correctly.
For example, benchmarks either repair schemas in advance or supply descriptions and domain knowledge with each question~\cite{spider,bird}, and enterprise systems often rely on human-supplied documentation~\cite{nl2kql, chen2025sqlbot} or on semantics provided indirectly through past questions and queries~\cite{rubiksql}. A study on enterprise warehouses found that supplying correct tables, attributes, and joins substantially improves accuracy~\cite{stonebraker-realworld-text2sql, rubicon}. LinkedIn's SQL Bot -- which combines generated context with human descriptions and user knowledge -- explicitly highlights human-led context curation as a way to further improve semantic accuracy~\cite{chen2025sqlbot,linkedin-sqlbot-blog}; similarly
a study on production telemetry found that the largest single improvement came from an existing data dictionary~\cite{bouattour2026enterprise-prompting}.
For HPC datacenter telemetry, end-to-end task success doubled for agents furnished with a hand-built ontology and metric catalog~\cite{davletiyarov2026symbolic}.
These cases illustrate the value of distilling semantics, but all depend on people for the relevant semantics.

When such documentation is absent, text-to-SQL systems rely on data-derived evidence, examples, and summaries of that evidence.  They supply this context to LLMs at query time, and, like query-time exploration, rely on the LLM to infer the necessary semantics while answering.
Agentic systems can investigate further~\cite{chen2025sqlbot,chess}, but still do so on the critical path of each question, incurring the latency, repetition, and inconsistency described in \cref{sec:motivation-challenges}.

By contrast, \sysname{}'s focus is to distil semantics themselves from the evidence, rather than indexing the evidence and deferring semantic interpretation to query time.  \sysname leverages examples and data profiles, but only during its offline investigation.  The result is a small set of semantic schemas that directly convey semantics.

\fakepara{Other Consumers.}
\label{sec:related:consumers}
Other tasks can benefit from knowing telemetry semantics, such as incident investigation and query auditing.
LLM-based root-cause analysis is a closely related example~\cite{rcacopilot,llm-agents-rca}; current systems obtain the necessary telemetry knowledge largely from people.
For example, some agents can query telemetry directly, relying on examples from skills and runbooks~\cite{llm-agents-rca}.
Other agents rely on specialized tools provided by engineers~\cite{rcacopilot, diviner} or derived from runbook query templates~\cite{stepfly}.
These approaches limit how much telemetry the agent must interpret itself.
However, when agents do interpret telemetry, semantic misreads are common; in benchmarks, wrong semantics appear in 62--86\% of failed investigations, and missing data is misread as healthy in 30--44\%~\cite{lu2026beyondfl}.
\sysname{}'s semantic schemas allow such agents to query telemetry directly for incidents that no handler or guide anticipates, and provide semantics that can be used to audit guides.

\fakepara{Investigation Coverage and Completion.}
\label{sec:related:coverage}
\sysname{} guides an open-ended investigation, using obligations to track the agent's task progress (\cf~\cref{sec:approach-coverage}).
Other exhaustive tasks are tracked as fixed checklists, \eg MemDocAgent documents every code unit in a repository~\cite{memdocagent} and SearchOS fills every cell of an evidence table~\cite{searchos}.
Obligations differ; they track whether a specific question was investigated, not whether an output exists.
Many semantic classes do not apply to a given subject, so obligations allow for explicit no-finding outcomes.

Research agents must also decide when they have gathered enough evidence.
Don't Stop Early has agents state the evidence each research step requires and judge when it has been gathered~\cite{dont-stop-early}.
Other systems estimate progress: RAAC uses novelty and coverage signals~\cite{raac}, AutoKD stops when no new insights appear~\cite{autokd}, and DBAutoDoc stops when descriptions stabilize~\cite{nagarajan2026dbautodoc}.
For \sysname, such approaches would enable an agent to continue gathering evidence and refining the gathered semantics, but can still leave some semantic questions unresolved if the agent chooses not to pursue them.

%% file: sections/08-discussion.tex
\section{Discussion}
\label{sec:discussion}

\fakepara{Deployment.}
\sysname has been integrated with three \msft services, and its output semantic schemas have been used for a variety of use-cases.  For one service, \sysname was integrated with a coding agent harness plugin for use by the service's engineers and DRIs.  Between May -- September 2026, semantic schemas were used for many tens of thousands of queries issued with the plugin, and in September they accounted for 89\% of all queries.

\fakepara{Use Cases.}
Semantic schemas help with a range of tasks beyond direct question-answering.
Users have highlighted using schemas to investigate issues that runbooks do not cover, to write safer alerting and automated-remediation queries, and to assist in authoring new runbook scenarios.
Semantic schemas have been used to identify and fix bugs in existing runbooks; in one service's incident-response agent skills, 266 bugs were found across 169 files.
Semantic schemas also help identify inconsistencies across replicated databases, which are common with both regional sharding and leader/follower designs.  The database is permissive: replicas can differ in which columns exist, their types, stored function definitions, and data completeness.  Many convenience functions that aggregate over replicas have bugs that make them silently wrong.
In our ongoing work, we are integrating \sysname with an internal automated incident investigation and remediation system.
\looseness=-1

\fakepara{Freshness.}
\sysname supports incrementally refreshing its knowledge graph in response to changes in a database's physical schema.
Detecting drift in a database's physical schema or in a service's instrumentation and configuration can be done mechanically.  Updating or correcting an existing schema is cheap compared to re-discovering semantics from scratch.

\fakepara{Query-Log Pollution.}
The growing use of agentic querying (\cref{fig:intro-agent-share}) has led to a rise in query log pollution from agents' trial-and-error exploration.
We already observe many faulty queries in our query logs, including automated and copied queries that repeat the same error many times.
\sysname{} mitigates this by treating mined patterns as evidence to corroborate with ground-truth source code, rather than as fact.

%% file: sections/09-conclusion.tex
\section{Conclusion}
\label{sec:conclusion}

We presented \sysname{}, a system that discovers the semantics of production telemetry offline, so that agents do not need to rediscover them through query-time exploration.
\sysname's agents investigate data, query logs, documentation, and source code; they are guided by known classes of semantics and tracked by obligations; and they record findings in a knowledge graph used by query-time agents.
\sysname raises answer correctness from 27.5\% to 82.8\% and cuts total database CPU load by 11.3\texttimes{}.

%% file: sections/10-appendix.tex
\setcounter{secnumdepth}{4}
\section{Appendix}
\label{sec:appendix}

\input{appendices/01-agent-exploration}
\input{appendices/02-semantic-classes}
\input{appendices/03-handlers}
\input{appendices/04-question-examples}

%% file: appendices/01-agent-exploration.tex
\input{tables/tbl-mot-exploration-patterns}

\subsection{Agent Exploration}
\label{sec:appendix-agent-exploration}

\Cref{tab:mot-exploration} catalogs exploration patterns observed across 100 production \appservice{} agent sessions,
supplementing the selected patterns discussed in~\cref{sec:motivation}.
The tables distinguish sessions that do free-form exploration, with sessions that used runbooks to guide their queries.  Runbook-guided sessions follow documented diagnosis steps, but often perform additional exploration or validation queries beyond those prescribed in the runbooks.

\clearpage

%% file: tables/tbl-mot-exploration-patterns.tex
\begin{table*}[b]%
\centering%
\scriptsize%
\linespread{0.90}\selectfont%
\renewcommand{\arraystretch}{0.92}%
\classgroupinit{\textwidth}%
\settowidth{\cgclsw}{\clsref{E99}}%
\setlength{\cglast}{\dimexpr\cginner-\cgclsw-14pt-0.125\textwidth-0.08\textwidth\relax}%
\classgroupcols{@{}p{\cgclsw}@{\hspace{4pt}}>{\raggedright\arraybackslash}p{0.125\textwidth}@{\hspace{4pt}}>{\raggedright\arraybackslash}p{\cglast}@{\hspace{4pt}}>{\raggedleft\arraybackslash}p{0.04\textwidth}@{\hspace{2pt}}>{\raggedleft\arraybackslash}p{0.04\textwidth}@{}}%
\begin{tabular}{@{}c@{}l@{}}
\toprule
\classgrouphead{ & Exploration Pattern & Description & Scripted & Non-scripted \\}
\midrule
\classgroup{Locating}{
  \clsref{E1} & \textbf{Schema search} &
  Searches catalog names or descriptions to locate relevant tables, \eg \texttt{.show tables | where DocString contains "deployment"}. &
  21\% & 36\% \\
  \clsref{E2} & \textbf{Table search} &
  Fires the same query at multiple candidate tables to locate relevant tables, \eg searching \texttt{Message has ``eus03''} across multiple tables. &
  41\% & 60\% \\
  \clsref{E3} & \textbf{Column search} &
  Searches type-compatible columns to locate a known value, \eg \texttt{EventMessage has site or Details has site}. &
  71\% & 79\% \\
  \clsref{E4} & \textbf{Keyword search} &
  Searches alternative spellings, casings, or synonyms of a target term, \eg \texttt{has\_any("Recycle", "recycle", "refresh")}. &
  53\% & 71\% \\
  \clsref{E5} & \textbf{Keyword guessing} &
  Invents literal strings related to the input question and searches for them, \eg \texttt{has\_any("cluster", "decommission", "capacity")}. &
  50\% & 76\% \\
  \clsref{E6} & \textbf{Encoding speculation} &
  Guesses the encoding for a target value, \eg guessing that HTTP \texttt{PUT} is encoded as \texttt{"Verb: PUT"} inside \texttt{Operation}; trying a cluster identifier with and without \texttt{ms-}. &
  7\% & 26\% \\
  \clsref{E7} & \textbf{Database search} &
  Searches database instances to identify which contains data for an entity, \eg which regional replica holds an application's event data. &
  40\% & 33\% \\
}
  \addlinespace
\classgroup{Characterizing}{
  \clsref{E8} & \textbf{Metadata inspection} &
  Inspects database metadata, \eg listing tables, reading column names and types, viewing stored function bodies. &
  29\% & 60\% \\
  \clsref{E9} & \textbf{Sampling} &
  Inspects a few raw records to see example values; optionally filters, \eg \texttt{where strlen(RequestContent) > 700 | take 3}. &
  83\% & 93\% \\
  \clsref{E10} & \textbf{Group sampling} &
  Inspects example records from different groups, \eg \texttt{summarize SampleMessage=take\_any(EventMessage) by EventId}. &
  40\% & 19\% \\
  \clsref{E11} & \textbf{Field presence} &
  Checks whether a field is populated in the selected rows, \eg \texttt{summarize Present=countif(isnotempty(Placement))}. &
  12\% & 21\% \\
  \clsref{E12} & \textbf{Field co-population} &
  Identifies whether fields are co-populated, \eg \texttt{summarize count() by isnotempty(OperationName), isnotempty(Operation)}. &
  0\% & 2\% \\
  \clsref{E13} & \textbf{Vocabulary enumeration} &
  Enumerates observed values in a column or a filtered group of rows, \eg \texttt{summarize Operations=make\_set(Operation) by EventId}. &
  22\% & 31\% \\
  \clsref{E14} & \textbf{Top values} &
  Finds common values by occurrence, \eg \texttt{summarize SiteCount=count() by sitesku | order by SiteCount desc}. &
  31\% & 48\% \\
  \clsref{E15} & \textbf{Numeric profiling} &
  Measures a column's numeric range or distribution to investigate its representation, using bounds, percentiles, or histograms. &
  0\% & 2\% \\
  \clsref{E16} & \textbf{Cardinality} &
  Tests whether an identifier maps to one or several rows or values, \eg \texttt{summarize Keys=dcount(UsageRecordRowKey) by Path}. &
  9\% & 10\% \\
  \clsref{E17} & \textbf{Temporal discovery} &
  Checks the time span of recorded observations for an entity, \eg \texttt{summarize EarliestRetained=min(TIMESTAMP), LatestInWindow=max(TIMESTAMP), Rows=count()}. &
  47\% & 62\% \\
}
  \addlinespace
\classgroup{Chaining}{
  \clsref{E18} & \textbf{Value propagation} &
  Uses a discovered value or set of values as a filter or parameter in a later query, \eg enumerating operations and then filtering to a discovered value, \texttt{Operation == "InstallSiteExtension"}. &
  98\% & 95\% \\
  \clsref{E19} & \textbf{Targeted drilldown} &
  Increase the detail on rows or values of interest that were summarized or truncated in earlier steps, \eg retrieving complete text for selected records after a truncated preview. &
  97\% & 98\% \\
  \clsref{E20} & \textbf{Structure drilldown} &
  Inspects payload structure within list or JSON columns for subsequent characterization, \eg enumerating nested keys with \texttt{bag\_keys}. &
  3\% & 12\% \\
  \clsref{E21} & \textbf{Entity resolution} &
  Finds other values used to refer to the same entity, \eg mapping a hostname to its \texttt{SiteName} and \texttt{RuntimeSiteName}. &
  21\% & 17\% \\
  \clsref{E22} & \textbf{Relationship expansion} &
  Follows relationships to connected entities, \eg from an application to its workers, then to other applications sharing those workers. &
  24\% & 31\% \\
}
  \addlinespace
\classgroup{Reconstructing}{
  \clsref{E23} & \textbf{Entity reconstruction} &
  Joins records of different properties of the same entity for subsequent characterization, \eg combining a site's root-directory record with cache and runtime attributes from inventory. &
  26\% & 21\% \\
  \clsref{E24} & \textbf{Temporal reconstruction} &
  Aggregates repeated observations of an entity to characterize its temporal behavior, \eg time-binning records to examine reporting cadence, recurring patterns, or state changes. &
  16\% & 7\% \\
  \clsref{E25} & \textbf{Lifecycle reconstruction} &
  Combines observations of different lifecycle stages to characterize an entity's lifecycle, \eg pairing start and completion messages by activity identifier to recover an operation's interval. &
  10\% & 19\% \\
}
  \addlinespace
\classgroup{Validating}{
  \clsref{E26} & \textbf{Parse probing} &
  Tests an assumed parsing rule by inspecting extracted text, parsed types, and keys, \eg checking \texttt{gettype(Root)} after \texttt{parse\_json}. &
  10\% & 21\% \\
  \clsref{E27} & \textbf{Join validation} &
  Checks whether a proposed join associates observations across tables, \eg joining request and TLS records, then calculating \texttt{Requests=count(), Matched=countif(isnotempty(ConnectionId))}. &
  5\% & 5\% \\
  \clsref{E28} & \textbf{Intermediate inspection} &
  Exposes an intermediate result to check what a multi-stage probe is using, \eg returning a computed deployment identifier with \texttt{print deploymentId}. &
  17\% & 10\% \\
}
  \addlinespace
\classgroup{Correcting}{
  \clsref{E29} & \textbf{Query repair} &
  Corrects an invalid query after an error, \eg replacing \texttt{Cs\_uriStem} with \texttt{Cs\_uri\_stem} or rewriting a failing time-range expression. &
  57\% & 64\% \\
  \clsref{E30} & \textbf{Predicate relaxation} &
  When a query returns empty or sparse results, backtracks by removing or broadening potentially restrictive predicates, \eg replacing an exact instance match with a substring search. &
  62\% & 76\% \\
  \clsref{E31} & \textbf{Window widening} &
  Widens a probe's time window after uninformative results to check whether the original interval excluded relevant observations. &
  36\% & 45\% \\
}
  \addlinespace
\classgroup{Repair}{
  \clsref{E32} & \textbf{Blind retry} &
  Repeats a failed or uninformative query against the same source without changing it. &
  2\% & 2\% \\
  \clsref{E33} & \textbf{Timeout shrink} &
  Reduces a probe's scope after a timeout, \eg retrying a certificate search over eight days instead of twelve. &
  16\% & 17\% \\
  \clsref{E34} & \textbf{Memory repair} &
  Restructures a query after a memory-budget failure. &
  2\% & 7\% \\
  \clsref{E35} & \textbf{Result condensation} &
  Replaces oversized raw results with compact summaries, \eg returning counts and time bounds by source table after a packed-record search exceeds the 64\,MB result limit. &
  26\% & 29\% \\
}
  \addlinespace
\classgroup{Economy}{
  \clsref{E36} & \textbf{Synthetic dry run} &
  Checks a query's output structure without retrieving observations, \eg using \texttt{take 0} to inspect the returned column list. &
  2\% & 2\% \\
  \clsref{E37} & \textbf{Scope/window trade} &
  Narrow one dimension's filters when widening another, \eg tightening a time window while broadening a source filter. &
  3\% & 7\% \\
  \clsref{E38} & \textbf{Column pruning} &
  Limits response width by returning fewer columns, \eg \texttt{project PreciseTimeStamp, Level, Msg}. &
  97\% & 98\% \\
  \clsref{E39} & \textbf{Value pruning} &
  Truncates long column values so one value does not consume the response or agent context, \eg \texttt{substring(Msg,0,500)}. &
  34\% & 43\% \\
}
\bottomrule
\end{tabular}%
\caption{Query-time exploration strategies used by agents to infer telemetry semantics, discussed in~\cref{sec:motivation}.  Analysis covers 100 \azureappservice agent sessions.  We identify the main strategies used and calculate the percentage of sessions in which each strategy occurs, distinguishing scripted agents ($n=58$) and non-scripted agents ($n=42$).}%
\label{tab:mot-exploration}%
\end{table*}

%% file: appendices/02-semantic-classes.tex
\subsection{Telemetry Nuances and Semantic Classes}
\label{sec:appendix-semantic-questions}
\label{appendix-data-nuances}
\label{sec:recurring-failures}

The motivating example in~\cref{sec:motivating-example-storage} illustrated the pitfalls of unnormalized, overloaded telemetry tables: that a table can have non-obvious, non-intuitive semantics.
A correct query must be aware of those semantics, even if they are not immediately apparent from the table schema or column names.
Here we provide examples of unintuitive semantics that arise in production telemetry and the consequence those semantics have for writing correct queries.
We refer throughout to \cref{tab:missing-semantics} which enumerates 56 examples, labelled \clsref{B1}--\clsref{B56}.
We group the examples by their corresponding class of semantic heterogeneity~\cite{bergman-semantic-heterogeneity}.

\fakepara{Producer-Oriented Telemetry.}
A telemetry table reflects one producer's \emph{view} of the service.
It is produced by service-level source-code instrumentation that was written for the service's own immediate needs, before downstream analytical uses were fully known.
Developers instrument a code path, attach arbitrary named fields, and emit events without negotiating a service-wide data model.
This flexibility is essential for developers to iterate quickly, but the resulting table represents the producer's vantage point and is determined by choices that are unstated: what was recorded, at what granularity, under what conditions, and in whose vocabulary.
For example, tables can be implicitly scoped to a subpopulation, because the producer only emits rows when certain conditions are met (\clsref{B37}).  Entities can lack properties and relationships that the producer chose not to record (\clsref{B10}).  Column names and values are expressed with source-level vocabulary, which can mislead consumers if terms are not consistent with their expectations (\clsref{B24}).  Data formats (\clsref{B1}) and units (\clsref{B17}) mirror the code-level representations.

Consequently, to turn a high-level question -- is a cluster healthy, what became of a request -- into a correct query, the query author must know what the producer's view of the service contains and how it is represented.  This is not written down anywhere and often not obvious from the data.

\fakepara{Lack of Normalization.}
Telemetry backends do not normalize incoming telemetry.  They do not extract meaningful entities, disentangle combined entities, or standardize measurements.
Instead, backends write telemetry tables as-is, leaving the identity, units, and structure inside the values themselves.
This reduces ingestion costs at high throughput and avoids the continuous maintenance overhead of developers agreeing on, and adhering to, a service-wide data model.
However, the resulting tables are wide, flat, and sparsely populated unions of everything their producers emit, and consumers must implicitly normalize it in order to query the data correctly.
For example, a single table often overloads multiple event types, each populating a different subset of columns, such as regionalized accounts in our example; we observe one \appservice{} table that has grown into a union of about 170 event sources spanning 449 columns (\clsref{B4}).

A single table will often observe properties of multiple entities simultaneously -- \eg process, VM, host, cluster, and region columns -- yet the granularity of a row will only correspond 1-to-1 with one of those entities, with higher multiplicity for the others and implied relationships between them -- e.g. physical containment -- so a query may inadvertently miscount entities (\clsref{B12}), misinfer relationships (\clsref{B49}), or misattribute properties (\clsref{B30}).  Conversely, the state of an entity may be scattered across multiple tables, requiring joins to unify (\clsref{B7}).

We observe similar at column granularity, where the value space is often overloaded and values raw: arbitrary sentinel values instead of nulls (\clsref{B27}), enums that aren't disjoint (\clsref{B6}), and overloaded units (\clsref{B15}), scale (\clsref{B16}), and types (\clsref{B20}).  Attributes go unextracted, \eg multiple identifiers fused into one (\clsref{B21}), columns with JSON objects (\clsref{B22}) or CSVs with positional semantics (\clsref{B29}), attributes that are only parsable from plaintext (\clsref{B9}), and transposed tables where attribute names are data values (\clsref{B14}).

Unnormalized data leaves the consumer with a difficult task: to query correctly, they must also implicitly know how to normalize the data.  A query must correctly scope rows to the entity of interest, handle row multiplicity, extract properties, and disambiguate the meaning of columns.
This is an instance of the \emph{view mapping} problem, well explored in the data integration literature~\cite{halevy-aqv-survey,halevy-data-integration}: consumers must map their question onto the producer's view of the service.
However, view definitions for telemetry are implicit and induced by code, so the semantics of the views are unstated.  Instead, consumers are left to infer this definition, typically by reverse-engineering the data -- as illustrated in our example this is brittle and error-prone.

\fakepara{Heterogeneous Producers.}
A service as a whole has many producers, and each producer is free to make its own choices about what to record, how to represent it, and how to name it.
This is \emph{semantic heterogeneity}, long studied in the data integration literature, where independent parties model the same domain and diverge in naming, representation, and meaning~\cite{batini-schema-integration,sheth-larson-federated,halevy-data-integration,rahm-bernstein}.
In telemetry, those parties are not separate organizations but separate developers instrumenting separate code paths, within and across services, over years.
Most services follow familiar designs, with well-understood components and lifecycles -- instances, clusters, deployments, states, results, etc. -- yet this common vocabulary is often overloaded, ambiguous, or context-dependent.  Across producers, the same concept can be represented under different names (\clsref{B2}), values (\clsref{B23}), units (\clsref{B17}), or types (\clsref{B19}).  Conversely, the same name or value can carry different meanings in different contexts (\clsref{B3}).  The same entity might be observed by multiple producers that differ in the properties and relationships recorded, how those are recorded, and how the entity is identified (\clsref{B26}).  The same-named table can differ across clusters (\eg regional peers), holding entirely different entities (\clsref{B11}), the same entities with different contents (\clsref{B8}), or the same entities under a different layout (\clsref{B2}).
Semantic heterogeneity compounds the view mapping problem for consumers; they must reverse-engineer and reconcile \emph{every} relevant view.

\input{tables/tbl-mot-missing-semantics}

\fakepara{Reconstructing entities from observations.}
Telemetry is a record of a running service's state, which changes constantly as the service executes.  Thus the emitted telemetry is a stream over time of instantaneous observations or rollups over windows of time.
Consumers of telemetry likewise pose temporal questions: what is the state \emph{at points in time} or how does it change \emph{over time}.
To answer these questions usually requires inferring state at instants that may not have been directly observed, leveraging external knowledge about how entities behave over time.  This gives rise to two further classes of heterogeneity:
\newline
\emph{Observational heterogeneity} concerns what a single observation contains.  Telemetry commonly takes one of three forms: event deltas recording changes to an entity; snapshots that record an entity's current state; and rollups aggregating an entity's state -- typically metrics -- over a time window.  Each form has different semantics that impact the shape of a query; the same query over different representations will return different results.  Nothing in a schema declares which form a table holds, its name is no guide (\clsref{B32}).  Producers often emit aggregates over unstated windows (\clsref{B34}); they can decompose observations into multiple rows (\clsref{B33}); and in all cases the absence of rows can carry a different meaning (\clsref{B52}).
\newline
\emph{Temporal heterogeneity} concerns what may be inferred when we interpolate between observations or aggregate observations over time, \eg if a VM is observed at $t_0$ and $t_2$, what can we infer of its state at $t_1$?  These semantics are not properties of the data but of the entity's class and lifecycle.  Different entity classes can have different semantics (\clsref{B51}); moreover, a given entity can have different semantics depending on its state at that point in time (\clsref{B50}).  Identities may not be stable; for example, a worker ID reappearing after a teardown may denote a successor rather than the original (\clsref{B53}).  Timestamps need not record when an observation was made (\clsref{B48}), and a table's meaning can drift as its producer evolves (\clsref{B55}).
\newline

\fakepara{Semantic Gap.}
These challenges together characterize a semantic gap: telemetry tables expose multiple unnormalized views of a service, none of which directly answer the consumer's question.  Instead, the consumer needs to map their question onto one or more views -- a task that requires understanding each view's semantics.  Those semantics, however, haven't been written down or preserved.

%% file: tables/tbl-mot-missing-semantics.tex
\begin{table*}[t]
\centering
\fontsize{7}{7.5}\selectfont
\renewcommand{\arraystretch}{0.95}
\classgroupinit{\textwidth}
\settowidth{\cgclsw}{\clsref{B99}}
\setlength{\cglast}{\dimexpr\cginner-\cgclsw-12pt-0.11\textwidth-0.42\textwidth\relax}
\classgroupcols{@{}p{\cgclsw}@{\hspace{3pt}}>{\raggedright\arraybackslash}p{0.11\textwidth}@{\hspace{4pt}}>{\raggedright\arraybackslash}p{0.42\textwidth}@{\hspace{5pt}}>{\raggedright\arraybackslash}p{\cglast}@{}}
\begin{tabular}{@{}c@{}l@{}}
\toprule
\classgrouphead{ & Category & Physical telemetry semantics & Consequence for correct querying \\}
\midrule

\classgroup{Language}{
\clsref{B1} & \textbf{Encoding} &
A front-end request log replaces spaces and non-ASCII characters inside field values with \texttt{+} to fit the space-delimited log format. &
Queries must encode filter values the same way and tolerate distinct original values becoming indistinguishable. \\
}
\addlinespace[2pt]
\classgroup{Conceptual}{
\clsref{B2} & \textbf{Case sensitivity} &
A firmware-version table has schema discrepancies on different regional replicas: firmware version is recorded in a column \texttt{version} on some clusters and \texttt{Version} on others. &
A cross-region union must rename the variants to one consistent column name. \\
\addlinespace[1pt]
\clsref{B3} & \textbf{Homonym} &
In a collector telemetry table, \texttt{Role} means the collector's machine function, whereas in a device inventory table, \texttt{Role} means a device's fabric.  \texttt{Management} appears as a value in both columns. &
A join on the identically named columns returns a small, plausible set of matches between unrelated concepts. \\
\addlinespace[1pt]
\clsref{B4} & \textbf{Generalization} &
An admin events table is overloaded with many event types, each populating a different small subset of the table's 449 columns. &
Treating the table as one uniform record type mixes unrelated payloads and mistakes inapplicable columns for missing measurements; \texttt{EventId} determines which columns apply. \\
\addlinespace[1pt]
\clsref{B5} & \textbf{Intra-aggregation} &
A QoS table records metric counts over five-minute intervals, including a count of 4xx responses, and a count of successful requests.  Requests that return 404 are counted in both categories. &
The categories overlap rather than partition requests: summing 4xx and 5xx counts gave one operation about 677,000 failures in an hour in which it failed twice; failures are total minus succeeded transactions. \\
\addlinespace[1pt]
\clsref{B6} & \textbf{Inter-aggregation} &
An admin events table lists individual VM families in its SKU column alongside a \texttt{cores} row containing their regional quota total. &
Summing all families counts both the components and their total; the aggregate row must be excluded. \\
\addlinespace[1pt]
\clsref{B7} & \textbf{Internal path} &
A service propagates a \texttt{MessageId} to correlate signals across components.  In one table it is recorded in a JSON \texttt{tags} string; in another it must be extracted from a \texttt{message} column where it is embedded as \texttt{MessageId:} or \texttt{MessageId=}. &
Correlating the signal across components requires extracting the ID differently from each table before joining; relying only on dedicated ID columns misses components. \\
\addlinespace[1pt]
\clsref{B8} & \textbf{Content discrepancy} &
Two clusters each publish a table with the same name and schema, with significant -- but not exact -- overlap in content. &
Treating the publications as interchangeable replicas gives inconsistent counts; comparing or combining them requires knowing their coverage and refresh schedules. \\
\addlinespace[1pt]
\clsref{B9} & \textbf{Missing attribute} &
A table tracks the state of configuration rules -- active, degraded, or expired -- in its rows, but does not have a dedicated state column, instead recording it in a free-text message column. &
Finding degraded rules requires recognizing state-specific messages across several event IDs; counting error messages is not a count of degraded rules. \\
\addlinespace[1pt]
\clsref{B10} & \textbf{Missing relationship} &
A relay connection table writes a row each time a tunnelled connection opens or closes, but these rows record no stream ID or relay endpoint; their endpoint URI column holds the notice text instead. &
Filtering by a relay URI silently excludes every successful connection on that relay; connections must be attributed through the site and worker instance that logged them. \\
\addlinespace[1pt]
\clsref{B11} & \textbf{Item equivalence} &
Tables named \texttt{LinkMetadata} exist in several clusters: one describes datacenter fabric links, while another team's table of the same name describes WAN router links. &
A query pointed at the wrong cluster runs and returns plausible link metadata for a different population; the shared table name does not establish equivalent entity sets. \\
\addlinespace[1pt]
\clsref{B12} & \textbf{Composite entity} &
Storage tenants can optionally configure zone-redundant storage for their data.  The storage cluster catalog table records this with additional rows: one row representing a hardware-less virtual entry, plus three physical zone entries.  Rack information is stored only on the physical rows; the geo-replication role appears only on the virtual row.&
Counting entries counts each such cluster four times, and grouping racks by each row's own geo-replication setting classifies geo-replicated capacity as unreplicated; physical rows must inherit the virtual entry's role. \\
\addlinespace[1pt]
\clsref{B13} & \textbf{Constraint mismatch} &
In a switch interface table, internal ASIC and management port names repeat across the line cards and supervisor of a modular switch chassis, so \texttt{deviceHostName} and \texttt{ifName} identify only front-panel ports. &
A latest-row-per-port query keyed on device and port name merges distinct line-card ports, about 42\% of streamed rows; port identity must include the sub-device in \texttt{deviceName}. \\
}
\addlinespace[2pt]
\classgroup{Domain}{
\clsref{B14} & \textbf{Schematic discrepancy} &
A table that mirrors records from a source SQL table stores each cell as a separate row, with \texttt{RowId}, \texttt{ColumnName}, and \texttt{ColumnValue} identifying the source row, source column name, and cell value. &
Counting telemetry rows counts cells, not records; queries must group cells by source-row identity and pivot them to reconstruct the original records. \\
\addlinespace[1pt]
\clsref{B15} & \textbf{Measurement type} &
A daily accounting table uses the same numeric \texttt{Quantity} column for byte-hours, disk-hours, operation counts, bytes, and object counts on different rows, according to the row's meter. &
Summing the column across meters adds unlike quantities; a query must establish what each meter measures before aggregating. \\
\addlinespace[1pt]
\clsref{B16} & \textbf{Cohort-dependent units} &
Two upstream feeds write rows to a storage history table: its \texttt{Ingress}, \texttt{Egress}, and \texttt{Tps} columns hold hourly totals for most storage accounts but per-second rates for managed disks whose names start with \texttt{md-dd-}. &
Reading \texttt{Tps} as a per-second rate overstates most accounts 3,600-fold, while dividing every row by 3,600 understates the per-second rows; the conversion must depend on the feed. \\
\addlinespace[1pt]
\clsref{B17} & \textbf{Units} &
Two related sibling tables record telemetry about the same transfers.  One has a column \texttt{DataRemainingInTb} while the other has \texttt{DataTransferInTb}.  The former divides bytes by $1024^4$ while the latter divides by $1000^4$. &
Combining or comparing the two introduces an error of about 10\% unless the values are first converted to either TB or TiB. \\
\addlinespace[1pt]
\clsref{B18} & \textbf{Precision} &
An accounting table's \texttt{TotalSizeInTB} column rounds each account's size to two decimal places, so 60\% of current rows hold exactly \texttt{0}. &
A zero is not an empty account: filtering \texttt{TotalSizeInTB == 0} selects accounts holding up to about 5~GiB; empty accounts must be identified from the unrounded size in the account inventory. \\
\addlinespace[1pt]
\clsref{B19} & \textbf{Primitive type} &
In a table that stores additional metadata about incidents, the \texttt{IncidentID} column stores strings, including composite and malformed values, while the originating incident warehouse stores the same incident IDs in an integer \texttt{IncidentID} column. &
Casting every value returns null for composites and silently drops them from an inner join, while extracting leading digits merges a composite into one incident; only all-digit values convert directly. \\
\addlinespace[1pt]
\clsref{B20} & \textbf{Type overload} &
A configuration table has a string column \texttt{ConfigurationValue} that includes values \texttt{True}/\texttt{False}, \texttt{true}/\texttt{false}, and \texttt{1}/\texttt{0} on different rows; rows for the same setting can still differ in capitalization across deployments. &
Sampling one spelling and filtering with \texttt{== "true"} misses enabled deployments that report \texttt{True}; queries must recognize the representations used for that setting. \\
\addlinespace[1pt]
\clsref{B21} & \textbf{Data format} &
An inventory table populates the \texttt{Link} identifier column by concatenating a cable's two device/port pairs into one lower-case string, and the stored orientation varies from cable to cable. &
Reversing the identifier finds no match, even though it describes the same cable; a query for a device's cables must check both endpoint positions. \\
\addlinespace[1pt]
\clsref{B22} & \textbf{Nested serialization} &
A snapshot table stores double-encoded JSON payloads in a string column, so parsing the column once still returns a string containing JSON. &
One decode returns a string rather than the expected object; queries must decode, cast to string, and decode again before accessing the payload's keys. \\
}
\bottomrule
\end{tabular}
\caption{
Examples of unintuitive semantics that arise in production telemetry, and the consequence those semantics have for writing correct queries.
We group the examples by their corresponding class of semantic heterogeneity~\cite{bergman-semantic-heterogeneity}.  \emph{Table continues on next page.}}
\label{tab:missing-semantics}
\end{table*}

\begin{table*}[t]
\ContinuedFloat
\centering
\fontsize{7}{7.5}\selectfont
\renewcommand{\arraystretch}{0.95}
\classgroupinit{\textwidth}
\settowidth{\cgclsw}{\clsref{B99}}
\setlength{\cglast}{\dimexpr\cginner-\cgclsw-12pt-0.11\textwidth-0.42\textwidth\relax}
\classgroupcols{@{}p{\cgclsw}@{\hspace{3pt}}>{\raggedright\arraybackslash}p{0.11\textwidth}@{\hspace{4pt}}>{\raggedright\arraybackslash}p{0.42\textwidth}@{\hspace{5pt}}>{\raggedright\arraybackslash}p{\cglast}@{}}
\begin{tabular}{@{}c@{}l@{}}
\toprule
\classgrouphead{ & Category & Physical telemetry semantics & Consequence for correct querying \\}
\midrule

\classgroup{Data}{
\clsref{B23} & \textbf{Value synonym} &
An error table's \texttt{Regions} column names public region \texttt{east-2} as \texttt{east2}; other tables use service-specific region codes such as \texttt{sfo}, \texttt{iad}, and \texttt{dub}. &
Filtering with a valid public region name can return no rows even when the region is represented; queries must translate into the service-specific internal vocabulary. \\
\addlinespace[1pt]
\clsref{B24} & \textbf{Value homonym} &
A container status column uses \texttt{Ready} for an unassigned pooled container and \texttt{ReadyForRequest} for an assigned container serving requests. &
Filtering for the familiar word \texttt{Ready} selects idle pooled containers rather than serving containers. \\
\addlinespace[1pt]
\clsref{B25} & \textbf{ID namespace} &
Two hosting systems write rows to the same events table using different deployment-naming conventions within the \texttt{Tenant} column. &
The corresponding column to join against in other telemetry depends on which system produced the row; using one join key silently excludes the other system's deployments. \\
\addlinespace[1pt]
\clsref{B26} & \textbf{ID format} &
A worker instance ID is recorded in different formats by different tables: one uses \texttt{\_} where the other uses \texttt{\_IN\_}. &
A direct string join finds no matches; queries must reconcile the formats and retain deployment scope because worker names repeat across deployments. \\
\addlinespace[1pt]
\clsref{B27} & \textbf{Missing-data sentinel} &
A metadata table uses \texttt{2001-01-01} to mean ``unknown date'' in a date column.&
The value is a valid, non-null date but means unknown; treating it as an actual lifecycle event corrupts age and duration calculations. \\
\addlinespace[1pt]
\clsref{B28} & \textbf{Default value} &
A reachability table writes a \texttt{Reachable} column as \texttt{false} either when a ping fails or when the device has no IPv6 loopback address to ping. &
Counting \texttt{false} as failed pings includes devices that were never tested; failures must be restricted to devices with an IPv6 loopback address. \\
\addlinespace[1pt]
\clsref{B29} & \textbf{Element ordering} &
An events table combines multiple measurements into a single row.  It stores comma-separated names in \texttt{DataKeys} and corresponding values in \texttt{DataValues}. Linux rows omit one element that is present in Windows rows. &
A fixed position lookup reads different measurements for different platforms; queries must resolve positions from the field names. \\
}
\addlinespace[2pt]
\classgroup{Observational}{
\clsref{B30} & \textbf{Observer identity} &
In a counters table, each row's \texttt{Cluster}, \texttt{Tenant}, and \texttt{RoleInstance} columns identify the telemetry collector, not the device being measured, which is actually identified by \texttt{deviceHostName}. &
Filtering these fields by the requested geography selects collection infrastructure rather than device location; regional device queries must join \texttt{deviceHostName} to a different device inventory table. \\
\addlinespace[1pt]
\clsref{B31} & \textbf{Observer outcome} &
In a front-end request log, \texttt{WorkerHttpStatus} is the status the front end received from its proxy call, so it reads 502 both when the application returned 502 and when the proxy call to the worker failed. &
Counting \texttt{WorkerHttpStatus == 502} as application errors attributes platform failures to customers; application errors must be separated using the substatus and routing columns. \\
\addlinespace[1pt]
\clsref{B32} & \textbf{Snapshot versus event} &
One table polls for network state and emits a row on every poll, while another table only emits a row when the state changes. &
Counting rows measures repeated observations in one table and state updates in the other; detecting changes requires comparing polls, not counting their rows. \\
\addlinespace[1pt]
\clsref{B33} & \textbf{Transport chunk} &
A table recording calls to a particular API records multiple rows per request, with each row corresponding to a different body chunk.  The same request ID repeats across several rows with different chunk numbers. &
Counting rows overstates request volume; count first chunks or distinct request IDs, and retain the chunk number when identifying individual rows. \\
\addlinespace[1pt]
\clsref{B34} & \textbf{Windowed rollup} &
A metrics table aggregates measurements over a five-minute window and its \texttt{Timestamp} field records when the window was flushed.  No column records the window start or duration. &
Treating the timestamp as the observation time places activity up to five minutes late, and timelines must assign each row to the preceding five minutes. \\
\addlinespace[1pt]
\clsref{B35} & \textbf{Re-emission} &
A job ingests syslogs into a table every minute; each job ingests the previous 30 minutes of logs. &
The same entry repeats 31 times; queries must deduplicate before counting. \\
\addlinespace[1pt]
\clsref{B36} & \textbf{Sampling weight} &
An events table logs every failed, slow, or retried request, but only 0.1\% of fast successful ones; each row's \texttt{SamplingRate} records the rate that applied. &
Ratios over raw rows overstate errors sevenfold; counts, rates, and percentiles must weight each row by \texttt{SamplingRate}. \\
\addlinespace[1pt]
\clsref{B37} & \textbf{Threshold emission} &
A CPU health table contains a row only when device CPU utilization exceeds 80\% in a five-minute window. &
Treating missing rows as zero utilization understates load; absence can mean below-threshold utilization, an out-of-scope device, or unavailable telemetry. \\
\addlinespace[1pt]
\clsref{B38} & \textbf{Selective capture} &
A request log table mixes two types of rows: request rows and overall health records.  Request rows only include failed or slow requests, and applications can disable their capture. &
Treating these rows as all requests biases latency and failure estimates; queries must separate request records and account for the selection rules. \\
\addlinespace[1pt]
\clsref{B39} & \textbf{Caller-dependent visibility} &
When queried, an API log's message column returns different text according to the caller's access rights, with selected content redacted for less-privileged callers. &
Searching for a failure signature can return fewer matches for a less-privileged caller on the same records; absence of the text does not establish absence of the failure. \\
\addlinespace[1pt]
\clsref{B40} & \textbf{Unconfirmed action} &
A configuration table records an event when a configuration-change is initiated, whether or not the change then takes effect, and records no result. &
Every row looks like an applied change; the setting in force must be confirmed in the applied-configuration log. \\
\addlinespace[1pt]
\clsref{B41} & \textbf{Intended versus observed} &
In an inventory table, \texttt{OSVersion} records the last observed running version, while \texttt{FirmwareProfile} records the ID of the overall software profile.  Details of the software profile -- including the intended OS version -- can be looked up in a different table.  The intended OS version can differ from the last observed version, particularly when rolling out a new profile. &
An assigned version does not prove that a rollout completed; the target OS version must be resolved and compared with the observed version. \\
\addlinespace[1pt]
\clsref{B42} & \textbf{Pipeline loss} &
An ingestion pipeline consistently drops events in minutes :55--:59 of each hour. &
A missing progress row does not imply an event did not occur. \\
}
\bottomrule
\end{tabular}
\caption{\emph{Continued from previous page}. Examples of unintuitive semantics that arise in production telemetry, and the consequence those semantics have for writing correct queries.
We group the examples by their corresponding class of semantic heterogeneity~\cite{bergman-semantic-heterogeneity}.  \emph{Table continues on next page.}}
\end{table*}

\begin{table*}[t]
\ContinuedFloat
\centering
\fontsize{7}{7.5}\selectfont
\renewcommand{\arraystretch}{0.95}
\classgroupinit{\textwidth}
\settowidth{\cgclsw}{\clsref{B99}}
\setlength{\cglast}{\dimexpr\cginner-\cgclsw-12pt-0.11\textwidth-0.42\textwidth\relax}
\classgroupcols{@{}p{\cgclsw}@{\hspace{3pt}}>{\raggedright\arraybackslash}p{0.11\textwidth}@{\hspace{4pt}}>{\raggedright\arraybackslash}p{0.42\textwidth}@{\hspace{5pt}}>{\raggedright\arraybackslash}p{\cglast}@{}}
\begin{tabular}{@{}c@{}l@{}}
\toprule
\classgrouphead{ & Category & Physical telemetry semantics & Consequence for correct querying \\}
\midrule

\classgroup{Temporal}{
\clsref{B43} & \textbf{Cumulative versus delta} &
A counters table records a cumulative \texttt{pktsDropped} and \texttt{pktsDroppedDiff}, the change since the previous poll.  The latter is empty when there is no previous sample. &
Summing the cumulative column repeatedly counts the same history, while summing the change column misses drops in unwritten intervals. \\
\addlinespace[1pt]
\clsref{B44} & \textbf{Coherent publication} &
A table ingests work-in-progress account status reports daily; resolved reports disappear from newer batches.  &
Taking the latest row per account retains resolved reports; work-in-progress reports must be selected from the current batch only. \\
\addlinespace[1pt]
\clsref{B45} & \textbf{Freshness horizon} &
A throughput table loads hourly counters with a delay of approximately 4.4 days. &
A query for the last day returns no rows, and a seven-day window returns under three days of data; recent windows must be anchored on the newest loaded hour. \\
\addlinespace[1pt]
\clsref{B46} & \textbf{Batch timestamp} &
A counters table receives 30-second measurements, but buffers them for ingestion only every fifteen minutes.  The \texttt{Timestamp} column records the ingestion time after buffering, not the measurement window timestamp. &
Plotting the standard timestamp collapses fifteen minutes of samples to one instant; queries must use the separate \texttt{RoundedTimeStamp} column. \\
\addlinespace[1pt]
\clsref{B47} & \textbf{Time zone} &
In a catalog table, \texttt{LastUpdateTime} holds US Pacific wall-clock time labelled as UTC, while \texttt{CreationTime} in the same row is true UTC. &
To be usable, \texttt{LastUpdateTime} must be explicitly interpreted as Pacific time. \\
\addlinespace[1pt]
\clsref{B48} & \textbf{Cohort-dependent clock} &
A device status table populates \texttt{pollingTimeStamp} as supplied by the device: for one, it is the sample time, while for another it is the time the device last changed state. &
A recency filter on \texttt{pollingTimeStamp} can silently discard that device's live rows. \\
\addlinespace[1pt]
\clsref{B49} & \textbf{Time-valid relationships} &
In a counters table, the \texttt{Instance} and related columns carry different values before and after a failover, though the volume ID remains unchanged. &
A volume's historical counters can be misattributed to the wrong instance if the join uses the current instance rather than the instance at the time of the measurement. \\
\addlinespace[1pt]
\clsref{B50} & \textbf{State-dependent meaning} &
A reachability table records timeouts for every polled device, including ones that are in maintenance, repair, or provisioning. &
A timeout is expected for a device in maintenance but an incident candidate for one in production; interpreting it requires the device's lifecycle state at that time. \\
\addlinespace[1pt]
\clsref{B51} & \textbf{Lifecycle shape} &
Different tables can have different meanings for the same-named status values.  In workflow-related tables, the \texttt{completed} status is terminal; in a state-related table, \texttt{completed} does not preclude the entity from returning later under the same ID. &
The meaning of a state depends on the entity's lifecycle. \\
\addlinespace[1pt]
\clsref{B52} & \textbf{End by absence} &
In a state table that records session state, sessions can explicitly end, or can be removed implicitly by the load balancer.  The latter does not record an explicit end event. &
Filtering for end events can miss implicitly removed sessions. \\
\addlinespace[1pt]
\clsref{B53} & \textbf{Identifier reuse} &
In an events table, \texttt{ChildInstance} names a host slot rather than a unique ID.  After a guest VM is recycled, it can carry the same ID for a different application. &
Grouping events by this identifier merges unrelated workers; correlations must distinguish deployments and individual worker lifetimes. \\
\addlinespace[1pt]
\clsref{B54} & \textbf{Identifier churn} &
An alerts table uses an MD5 hash to identify alerts; however, the hash is based on source location, so it is not stable across builds. &
Comparing hashes across builds can report existing alerts as new; alerts must be followed across builds by lower-cased file, function, and title. \\
\addlinespace[1pt]
\clsref{B55} & \textbf{Definition drift} &
The conditions for populating a health table changed over time.  Originally the table used a seven-day lookback; it then used a three-day lookback for six months; thereafter a one-day lookback. &
A trend across those dates compares different conditions, so they not equivalent.  To compare them, dates must be segmented based on the lookback that applied. \\
\addlinespace[1pt]
\clsref{B56} & \textbf{Version drift} &
An API events table initially recorded only successful calls, but later enriched the schema with failure-related columns, and began including failed calls. &
Failure rates from older rows exclude every crashed or timed-out call, and the perceived jump in failures is a logging change, not a real increase. \\
}
\bottomrule
\end{tabular}
\caption{\emph{Continued from previous page}. Examples of unintuitive semantics that arise in production telemetry, and the consequence those semantics have for writing correct queries.
We group the examples by their corresponding class of semantic heterogeneity~\cite{bergman-semantic-heterogeneity}.}
\end{table*}

%% file: appendices/03-handlers.tex
\clearpage
\raggedbottom
\subsection{\sysname Handlers}
\label{sec:appendix:handlers}

\Cref{tab:handlers} enumerates the handlers implemented in \sysname, and the semantics that each one aims to capture.  Each handler supplies custom instructions for how the agent should investigate and author the corresponding facts.  Each handler can dictate the entity on which it applies, such as a column, or a column that is specifically an enum; and the cardinality of facts that can be authored.  Handlers can also establish dependencies on precomputed analysis (see \Cref{sec:appendix-querylog-analysis}).  Here, we give some concrete examples of instructions and payloads.

\subsubsection{Handler Example: Table Overview}
\label{sec:appendix:handlers:table-overview}

\begin{instructionquote}
Write one short orienting paragraph that situates the table for a reader seeing it
for the first time: what it records, what writes it, and at a high level where it
sits between upstream and downstream data.  Relate this description to the high-level
service architecture provided to you as input, and use service-level vocabulary.

Investigate:
\begin{itemize}[noitemsep,topsep=2pt,leftmargin=*]
\item What component or pipeline emits these rows, and what real-world event or signal a
    row corresponds to.
\item Where the table sits in the flow, what upstream source feeds it, and what downstream
    consumers, rollups, or sibling tables read from it.
\end{itemize}

This description is an orientation; other sections that you populate will elaborate on
specific details of this description.  Do not include unnecessary detail that belongs there,
do not repeat details already provided to you as input.  One sentence is fine for a thin or self-evident table.
\end{instructionquote}

{\footnotesize
\begin{verbatim}
public sealed record TableOverviewPayload
{
    [Required]
    [StringLength(int.MaxValue, MinimumLength = 80,
        ErrorMessage =
            "Description must be at least 80 characters")]
    [Description("Table description")]
    public required string Text { get; init; }
}
\end{verbatim}
}

\fakepara{Validation.}
The table overview handler is plaintext prose.  It is required for all tables, but only validates a minimum length.

\newpage

\input{tables/tbl-design-handlers}

\subsubsection{Handler Example: Sentinel Values}
\label{sec:appendix:handlers:sentinels}

\begin{instructionquote}
Sentinel values are specific column values whose meaning is non-literal (placeholders, convention-driven defaults, etc.) that consumers must know about.

To discover sentinel values you can:
\begin{itemize}[noitemsep,topsep=2pt,leftmargin=*]
\item Inspect column stats for over-represented single values, especially in string / enum columns.
\item Cross-check service documentation for known placeholders.
\item Cross-check source-code for field-initializer defaults in code (e.g. \texttt{int \_statusCode = -1;}) -- these are the strongest evidence that an observed sentinel is intentional rather than accidental.
\item Confirm on live data that the value is over-represented.
\item Probe explicitly for common sentinels: \texttt{-1}, \texttt{0} (when 0 is non-meaningful), \texttt{``N/A''}, \texttt{``Unknown''}, empty string, max-int values like \texttt{2147483647}
\item Check commonly filtered values from query log analysis.
\end{itemize}

For each confirmed sentinel, check querylog analysis to see whether existing queries frequently
filter it; if not, directly query the querylog to see if it is ever filtered.  This does
not invalidate the sentinel; it only provides context for its prevalence.

Identify a recommended filter (e.g. \texttt{StatusCode != -1}, \texttt{Region != ``unknown''}) so consumers
can compose exclusions without re-deriving the predicate. A column can have zero or more than one sentinel value. Provide one entry per sentinel.
\end{instructionquote}

{\footnotesize
\begin{verbatim}
public sealed record SentinelPayload
{
    [Required]
    public required string Type { get; init; }

    [Required]
    public required string Value { get; init; }

    [Required]
    [StringLength(int.MaxValue, MinimumLength = 20,
        ErrorMessage =
            "Description must be at least 20 characters.")]
    public required string Description { get; init; }

    [Description(
        "Optional query fragment consumers can use to " +
        "exclude this sentinel")]
    public string? RecommendedFilter { get; init; }
}
\end{verbatim}
}

\fakepara{Validation.}
The sentinels handler checks \texttt{Type} against the column's data type to validate that the sentinel value is appropriate for the column and validates \texttt{Value} for \texttt{Type}.  If \texttt{RecommendedFilter} is supplied, it validates the syntax of the snippet.

\clearpage

%% file: tables/tbl-design-handlers.tex
\begin{table*}[t]%
\centering%
\footnotesize%
\classgroupinit{\textwidth}%
\setlength{\cglast}{\dimexpr\cginner-12pt-0.20\textwidth-0.07\textwidth-0.03\textwidth\relax}%
\classgroupcols{@{}>{\raggedright\arraybackslash}p{0.20\textwidth}@{\hspace{4pt}}>{\raggedright\arraybackslash}p{0.07\textwidth}@{\hspace{4pt}}>{\raggedright\arraybackslash}p{\cglast}@{\hspace{4pt}}>{\raggedleft\arraybackslash}p{0.03\textwidth}@{}}%
\begin{tabular}{@{}c@{}l@{}}
\toprule
\classgrouphead{Handler & Subject & Description & Card. \\}
\midrule
\classgroup{}{
\textbf{Service identity} & service & Which service the cluster observes, what it does, and who operates it. & 1 \\
\textbf{Deployment topology} & service & How the service is physically deployed---regions, clusters, roles, scale units---and how that structure surfaces in the data. & 1 \\
\textbf{Ingestion behaviour} & service & How telemetry reaches the cluster: producers, latency, retention, and known completeness limits. & 1 \\
\textbf{Terminology} & service & Service jargon and the data it corresponds to, so that an operator's words resolve to columns and values. & $*$ \\
\textbf{Identifier conventions} & service & Cluster-wide identifier formats, their scope of uniqueness, and the normalization needed to compare them. & $*$ \\
\textbf{Evidence map} & service & Where the service's source repositories and documentation live, so later sessions can reach them. & 1 \\
}
\addlinespace
\classgroup{}{
\textbf{Database purpose} & database & What this database covers and when to query it rather than a sibling. & 1 \\
\textbf{Retention and configuration} & database & Retention windows, update policies, and other settings that bound what a query can see. & 1 \\
\textbf{Envelope columns} & database & Columns shared across most tables in the database, and the meaning they carry uniformly. & $*$ \\
\textbf{Table cohorts} & database & Cohorts of tables that share a producer or shape and their shared purpose. & $*$ \\
\textbf{Database terminology} & database & Terms whose meaning is specific to this database rather than the whole service. & $*$ \\
\textbf{Stored functions} & function & What each stored function computes, and whether it is an entry point or a helper. & 1 \\
}
\addlinespace
\classgroup{}{
\textbf{Purpose} & table & What the table records, which component emits it, and what questions it can answer. & 1 \\
\textbf{Row granularity} & table & What exactly one row represents---an event, a periodic snapshot, a completed operation---and what therefore may not be counted. & 1 \\
\textbf{Time semantics} & table & Which time column is authoritative, what the others mean, and which to filter on. & 1 \\
\textbf{Required scoping} & table & Filters that must be applied for a result to be meaningful, such as restricting to a live cohort. & $*$ \\
}
\addlinespace
\classgroup{}{
\textbf{Column meaning} & column & What each column holds, in the service's own terms. & 1 \\
\textbf{Value shape} & column & The physical format of a column's values, including packed, positional, and embedded structure. & $*$ \\
\textbf{Coded value spaces} & column & The set of codes a column takes and what each one means. & $*$ \\
\textbf{Sentinel values} & column & In-band values that stand for absence or failure and must be excluded before aggregation. & $*$ \\
\textbf{Column traps} & column & Columns that behave unlike their name suggests: polymorphic, conditionally populated, case-colliding, or misleadingly named. & $*$ \\
\textbf{Schema evolution} & table & Deprecated forms retained beside current ones, and which is live. & $*$ \\
\textbf{Concept-to-column map} & table & Where each architectural concept named at cluster scope appears in this table. & $*$ \\
\textbf{Table terminology} & table & Terms this table uses in a sense that differs from the service-wide one. & $*$ \\
}
\addlinespace
\classgroup{}{
\textbf{Joins} & table & Which tables join to this one, on which columns, in which direction, and with what transformation. & $*$ \\
\textbf{Related tables} & table & Tables that answer adjacent questions, and how they differ from this one. & $*$ \\
\textbf{Lifecycle declarations} & table & How this table participates in a request's path or an entity's lifecycle, which the cross-table subject later reduces. & $*$ \\
\textbf{Boundary seams} & table & Points where a flow crosses producers and its identifier changes, breaking naive correlation. & $*$ \\
\textbf{Cross-cluster differences} & table & Ways this table differs across clusters that nominally share its schema. & $*$ \\
}
\addlinespace
\classgroup{}{
\textbf{Idioms} & table & Recurring query fragments mined from usage and corroborated by the agent: filters, cohort predicates, parse expressions, deduplication, exclusions, and derived columns. & $*$ \\
\textbf{Function usage} & table & Which stored functions are used with this table, and which are entry points to it. & $*$ \\
}
\addlinespace
\classgroup{}{
\textbf{Recipes} & table & End-to-end queries and multi-step workflows for questions this table is commonly used to answer. & $*$ \\
\textbf{Intent mapping} & table & Natural-language questions and operator jargon, mapped to the query that answers them. & $*$ \\
}
\addlinespace
\classgroup{}{
\textbf{Coverage gaps} & table & What this table does \emph{not} record, and where the missing data lives instead. & $*$ \\
\textbf{Additional observations} & table & Findings surfaced during investigation that no other handler anticipated. & $*$ \\
}
\addlinespace
\classgroup{}{
\textbf{Correlation identifiers} & database & Identifiers that follow a request or entity across tables, and where each changes form. & $*$ \\
\textbf{Request and entity flows} & database & The sequence of tables a request or an entity's lifecycle passes through, and how to stitch them. & $*$ \\
}
\bottomrule
\end{tabular}
\caption{
\sysname implements \numhandlers handlers for different semantics classes.
Each handler applies to a different subject, such as a table, column, or cross-table relationship, and is included in different phases of the pipeline.
Handlers can permit minimum and maximum cardinalities, \eg min 0 (optional fact), min 1 (at least one fact required per subject), max 1 (at most one fact allowed per subject), $*$ (no bound on the number of facts).
\sysname enforces minimum cardinalities using obligations.
Handlers are listed in dependency order; \sysname runs investigation sessions following this order, with grouped handlers occurring concurrently within the same phase.}
\label{tab:handlers}
\end{table*}

%% file: appendices/04-question-examples.tex
\clearpage
\subsection{Operational Question Examples}
\label{sec:appendix-qa-examples}
\raggedbottom
\sloppy

In this section we give additional examples of questions used in~\cref{sec:evaluation}.  Each appears exactly as the answering agent receives it, except for anonymized identifiers.  We chose examples to illustrate a range of outcomes and reasoning challenges faced by the agents.  For each, we describe how the telemetry represents the facts the question depends on, the non-obvious semantics an answer depends on, and how \baselineagent and \sysnameagent investigated it across their four attempts.  Where relevant, we indicate which handler recorded the necessary facts for \sysnameagent to succeed.

\subsubsection{Isolated Volumes}
\label{sec:appendix-qa-isolated-volumes}
\begin{examplequote}
I'm about to request isolation for another noisy storage volume on wus-41. First I want to know which storage volumes were already isolated at 09:00 UTC on November 6, 2026. For each of them, how long had it been continuously isolated at that time, in hours?
\end{examplequote}
\fakepara{Telemetry Representation.} This question is answered by the \texttt{FileServerEvents} table, which records general events for file servers, including isolation enforcement messages. Isolation state is not recorded using start or end events; instead, while a file server isolates a volume, it writes two \texttt{Details} lines on each pass of its roughly 75-second main loop.
\fakepara{Non-Obvious Semantics.} A volume is only isolated while these lines continue to appear. Nothing is logged when an isolation lapses, so volume 47, whose lines stopped on November 5, is no longer isolated. Isolation can lapse and be re-applied, so a continuous isolation starts at the first line after the most recent long gap (for volume 44, 04:02 on November 5), not at the start of the lookback window.
\fakepara{\baselineagent (4/4 Correct).} The agent explored 12--17 tables and found the lines in \texttt{FileServerEvents} by keyword matching. A filtered row sample showed the isolation messages repeating about once a minute, and per-volume summaries showed gaps of hours to days, from which the agent inferred the heartbeat-style event structure and each volume's current isolation period. It answered correctly in 53--70 calls.
\fakepara{\sysnameagent (4/4 Correct).} The agent searched the schemas for ``storage volume isolation state'' and found \texttt{FileServerEvents}.  The table info included a fact about \emph{Volume Isolation} provided by the concept-to-column map handler and indicated the relevant columns.  The column info on the relevant columns described the repeated-message behavior.  The agent ran queries to confirm this interpretation, finding the long gaps, which the schema did not describe, and answered correctly in 14--17 calls.

\subsubsection{Slow SMB Sites}
\label{sec:appendix-qa-slow-smb-sites}
\begin{examplequote}
I'm investigating sustained slow SMB on volume-11 of wus-65 on November 4, 2026. How many different sites had slow SMB requests to the volume over that day?
\end{examplequote}
\fakepara{Telemetry Representation.} This question is answered by the \texttt{SMBEvents} table, which records file-system and SMB-handle problems on the file servers that host site content. Each request that reaches the 15\,s warning threshold appears as one EventId 1020 row, with the volume in \texttt{ShareName}. Sites are not recorded by name; only \texttt{SiteRootTruncated}, a truncated form of the site's directory path, is kept.
\fakepara{Non-Obvious Semantics.} \texttt{SiteRootTruncated} keeps the letter case of the path as the client opened it, so one site can appear in both lowercase and uppercase, and sites must be counted case-insensitively; 41 of the 73 sites on volume-11 appear in both forms. The value \texttt{*\textbackslash*} marks a path outside any site directory and must be excluded. Counting raw distinct values gives 115 instead of 73.
\fakepara{\baselineagent (0/4 Correct).} The agents inspected \texttt{SMBEvents} and one or two related tables, filtered to the day's EventId 1020 rows on the volume, and counted distinct \texttt{SiteRootTruncated} values, checking only for empty values. The few sample rows it viewed were all lowercase. All four attempts reported 115 sites instead of 73, in 6--9 calls.
\fakepara{\sysnameagent (4/4 Correct).} The agents searched the schemas for ``slow SMB requests'' and found \texttt{SMBEvents}. The column traps handler for \texttt{SiteRootTruncated} had authored two facts: lowercase it before counting, and exclude \texttt{*\textbackslash*}.  The column meaning and value shape handlers also exposed similar facts.  Confirming queries merged the case variants into 73 sites, and the agent answered correctly in 12--14 calls.

\subsubsection{DataService Failures}
\label{sec:appendix-qa-dataservice-failures}
\begin{examplequote}
I want to know if one of the data role instances on cluster wus-61 was failing more requests than its peers. Give me the failure rate of each data role between 12:00 and 13:00 UTC on November 8, 2026.
\end{examplequote}
\fakepara{Telemetry Representation.} This question is answered by the \texttt{DataServiceQoS} table, a five-minute rollup of the DataService's server-side request event. Each row holds \texttt{TotalTransactionCount} and \texttt{SucceededTransactionCount} for one instance, operation and caller build. The DataService writes the same event for each request it answers and for each loop iteration of its background threads.
\fakepara{Non-Obvious Semantics.} Background-thread rows, recognizable by a bracketed \texttt{OperationName} and an empty \texttt{ClientVersion}, count loop iterations rather than requests and must be excluded. On wus-61 they add 33,801 successful iterations to a particular data role instance, lowering its failure rate. The DataService also counts 404 responses as successes, so counting every status of 400 or above adds 2,126 failures to the same instance.
\fakepara{\baselineagent (0/4 Correct).} In three attempts, the agent computed failure rates from the wrong table with a similar name, that did not filter to the correct population. In the fourth, it identified the correct table, but incorrectly included the 33,801 background rows. The attempts took 9--13 calls.
\fakepara{\sysnameagent (4/4 Correct).} The agent searched the schemas with a paraphrase of the question and found \texttt{DataServiceQoS}.  In the table info, the row granularity handler had authored a fact about background thread rows sharing the table, identified by an empty \texttt{ClientVersion} and one transaction per loop iteration. The column traps handler recorded a fact that 404 counts as success.  The agent excluded background rows from its first query and answered correctly in 13--14 calls.

\subsubsection{File Access Latency}
\label{sec:appendix-qa-file-access-latency}
\begin{examplequote}
Between 14:00 and 15:00 UTC on November 7, 2026, what was the average latency for SMB read or write requests for wus-87's file servers?
\end{examplequote}
\fakepara{Telemetry Representation.} This question is answered by the \texttt{SMBCounters} table, which holds file-server performance counters. Per-request latency is not recorded; instead, for each SMB share and minute, \texttt{CounterValue} holds the mean of 5-second samples of a counter such as \texttt{`Avg.\,sec/Data Request'}, the read/write completion time in seconds, or \texttt{`Data Requests/sec'}, the request rate.
\fakepara{Non-Obvious Semantics.} A share-minute with no reads or writes reports an \texttt{`Avg.\,sec/Data Request'} of 0, an absent measurement rather than a fast request. On wus-87, 2,991 of the hour's 5,991 share-minutes are such zeros, and including them halves the average from 8.02\,ms to 4.02\,ms. Each share-minute also averages a different number of requests, so the per-request average weights each by its \texttt{`Data Requests/sec'}: 9.06\,ms.
\fakepara{\baselineagent (0/4 Correct).} The agent queried two general counter tables before finding \texttt{SMBCounters} by filtering table names. It averaged \texttt{`Avg.\,sec/Data Request'} over all 5,991 share-minutes, zeros included, without request weighting. All four attempts reported 4.02\,ms, in 12--15 calls.
\fakepara{\sysnameagent (0/4 Correct).} The agent searched the schemas with a paraphrase of the question and found \texttt{SMBCounters}. Although the column meaning handler documented that \texttt{CounterValue} is 0 on about half of SMB data-path rows because shares are idle, the schema did not explicitly include any facts stating that zero is an absent measurement or that latency should be request-weighted.  All four attempts reported 4.02\,ms, in 6--9 calls.

\subsubsection{Default-Route Next Hops}
\label{sec:appendix-qa-default-route-next-hops}
\begin{examplequote}
I'm checking default-route ECMP on the T2 spine routers in dc-07. At 03:00 UTC on November 13, 2026, how many next hops was each of these T2s using for its IPv4 default route?
\end{examplequote}
\fakepara{Telemetry Representation.} This question is answered by the \texttt{DefaultRoutes} table, which records the next hops of each network device's default route. There is no next-hop count or route-type column; instead, each poll of a device, every two to three minutes, writes one row per next hop.
\fakepara{Non-Obvious Semantics.} A \texttt{nextHop} of \texttt{0.0.0.0} is a local route, such as a discard default, not a neighbor. These T2s list it in every poll, so counting it adds one to each count.
\fakepara{\baselineagent (4/4 Correct).} The agent filtered table names across several databases for keywords such as ``route'' and ``ecmp'', inspecting 5--8 tables in all, and found \texttt{DefaultRoutes}. The agent listed each T2's next hops and saw one \texttt{0.0.0.0} entry in every poll, which it excluded on general networking grounds; it answered correctly in 20--32 calls.
\fakepara{\sysnameagent (4/4 Correct).} The agent searched the schemas with a paraphrase of the question and found \texttt{DefaultRoutes} as the top match.  The column traps handler documented to exclude the \texttt{0.0.0.0} placeholder before counting next hops, and the sentinel values handler explained that \texttt{0.0.0.0} is a default the device originates or discards locally, not a real gateway. After confirming queries, the agent answered correctly in 11--12 calls.

\subsubsection{Maintenance Scope}
\label{sec:appendix-qa-maintenance-scope}
\begin{examplequote}
Help me size a maintenance I'm planning to isolate SaaFD-compatible T1s in the dc-41 datacenter for Central US region.  How many of these T1s are there?
\end{examplequote}
\fakepara{Telemetry Representation.} This question is answered by joining \texttt{Devices}, the network-device inventory, to \texttt{DeviceMetadata}, which holds each device's build-out properties. Two columns are involved in determining a device's region: \texttt{Regions} records the physical region of the device's datacenter, and \texttt{LogicalRegion}, empty on 99.3\% of rows, records the canary region a device serves when that region is hosted in another region's datacenters.
\fakepara{Non-Obvious Semantics.} A device's region is \texttt{LogicalRegion} when set and its physical region otherwise, so filtering \texttt{Regions} on Central US also counts devices of a canary region hosted there. Of the 1,160 SaaFD-compatible T1s in dc-41, 24 serve that canary region, so Central US has 1,136.
\fakepara{\baselineagent (0/4 Correct).} The agent searched table and function definitions for ``SaaFD'' and found a stored function joining \texttt{DeviceMetadata} to \texttt{Devices}. The agent's summary of dc-41 listed all 1,512 T1s under Central US, and it saw \texttt{LogicalRegion} only as a column name and never queried it. All four attempts reported 1,160 instead of 1,136, in 12--29 calls.
\fakepara{\sysnameagent (4/4 Correct).} The agent searched the schemas for ``SaaFD-compatible T1 network devices inventory'' and similar phrases and found \texttt{DeviceMetadata}. The table info said to take a device's region from \texttt{LogicalRegion}, falling back to the physical region. The agent then read the \texttt{LogicalRegion} column info, where the column meaning and coded value spaces handlers described the canary region hosted in Central US. Its first query grouped dc-41's T1s by \texttt{LogicalRegion}, showing the 24 canary-region devices, and the agent answered correctly in 10--11 calls.

\subsubsection{New Exclusions}
\label{sec:appendix-qa-new-exclusions}
\begin{examplequote}
I'm auditing changes to the decom planner's cluster exclusion configuration over the summer. Which clusters had a new exclusion added to it during July 2026?
\end{examplequote}
\fakepara{Telemetry Representation.} This question is answered by the \texttt{ExclusionHistory} table, the daily history of cluster exclusions. Additions and deletions are not recorded as events; instead, the whole list is re-copied once a day, so each daily batch is a full snapshot keyed by \texttt{ClusterName} and direction, and a deleted entry stops appearing.
\fakepara{Non-Obvious Semantics.} \texttt{AddedOn} is not the creation time: hand-written entries copy it from an earlier entry, so it can be months off. Creation is the first daily batch containing the entry: three entries first copied on 2026-07-23 carry \texttt{AddedOn} 2026-03-02, and one with \texttt{AddedOn} 2026-07-30 first appeared on 2026-09-30.
\fakepara{\baselineagent (0/4 Correct).} The agent filtered the table list by keyword and inspected 2--3 tables. It treated \texttt{AddedOn} as the creation date, missing the three March-dated entries and including the September one despite noting its September \texttt{Timestamp}. One attempt saw two of the missing clusters among the entries' first timestamps but rejected first appearance as the addition date. The agent reported 5 clusters instead of 7, in 7--9 calls.
\fakepara{\sysnameagent (4/4 Correct).} The agent searched the schemas for ``cluster exclusion configuration changes new exclusion added'' and found \texttt{ExclusionHistory}. In the table info, the {row granularity} handler described the daily full snapshots and the {time semantics} handler described \texttt{AddedOn} hand-entered and ``not reliable for ordering''; in the column info, the {column meaning} and {column traps} handlers pointed to each entry's first daily batch. The agent checked July's daily batches and answered correctly in 8--12 calls.